%% file: main.tex
\RequirePackage[T1]{fontenc}
\documentclass[journal,onecolumn,10pt,letterpaper]{IEEEtran}
\usepackage{amsmath,amssymb}
\usepackage{graphicx,booktabs,array}
\usepackage{xurl}
\usepackage[unicode,hidelinks]{hyperref}
\hypersetup{pdftitle={Demand-Private Coded Caching in the Large-Cache Regime},pdfauthor={Yangbo Xu, Daming Cao, Xiaoyi Chen and Yinfei Xu}}
\DeclareMathOperator{\Unif}{Unif}
\DeclareMathOperator{\GL}{GL}
\DeclareMathOperator{\col}{col}

\newcounter{remark}
\newcommand{\statement}[2]{%
  \par\addvspace{.55\baselineskip}\noindent
  \refstepcounter{#2}\label{#2:\arabic{#2}}\textbf{#1~\arabic{#2}.}}
\newcommand{\remarktitle}[1]{%
  \par\addvspace{.55\baselineskip}\noindent
  \refstepcounter{remark}\label{remark:\arabic{remark}}\textit{Remark~\theremark\ (#1).}}

\begin{document}
\bstctlcite{IEEEcontrol}
\title{Demand-Private Coded Caching in the\\Large-Cache Regime}
\author{Yangbo Xu, Daming Cao, Xiaoyi Chen and Yinfei Xu%
\thanks{Yangbo Xu, Xiaoyi Chen and Yinfei Xu are with the School of Information Science and Engineering, Southeast University, Nanjing 210096, China (e-mail: yangboxu@seu.edu.cn; chen\_xy@seu.edu.cn; yinfeixu@seu.edu.cn).}%
\thanks{Daming Cao is with the School of Electronics and Information Engineering, Nanjing University of Information Science and Technology, Nanjing 210044, China (e-mail: dmcao@nuist.edu.cn).}%
}
\maketitle
\setlength{\abovedisplayskip}{8pt plus 2pt minus 3pt}
\setlength{\belowdisplayskip}{8pt plus 2pt minus 3pt}
\setlength{\abovedisplayshortskip}{3pt plus 2pt}
\setlength{\belowdisplayshortskip}{6pt plus 2pt minus 2pt}

\begin{abstract}
How much cache memory is needed to attain the single-user cut-set bound when each user's demand must remain private from every other user? We study a server holding $N$ independent files and serving $K$ non-colluding users, each with normalized cache size $M$. For $N,K\geq3$, we show that the optimal delivery rate equals $1-M/N$ if and only if $M\geq N[1+(K-1)(N-1)]/[1+K(N-1)]$. We also determine the adjacent linear segment of the optimal memory--rate tradeoff below this threshold, thereby characterizing the exact rate over two consecutive segments for general $N,K\geq3$. For three files and three users, the two segments together give the exact tradeoff from cache size $27/19$ to $3$, with a breakpoint at $15/7$. Our construction applies to all $N,K\geq2$. It combines random invertible transformations of the cached packets with perturbations generated by maximum distance separable codes across adjacent layers. We establish privacy for each user's complete observation, including the public decoding matrices. For the converse, we combine entropy equalities implied by demand privacy with recursive inequalities derived from correctness and submodularity. The resulting bound meets two consecutive operating points of the construction.
\end{abstract}


\input{sections/introduction}

\input{sections/system_model}
\input{sections/main_results}
\input{sections/achievability}
\input{sections/converse}
\input{sections/conclusion}

\appendices
\input{appendices/appendix_a}
\input{appendices/appendix_b}
\input{sections/acknowledgment}

\begingroup
\raggedright
\bibliographystyle{IEEEtran}
\bibliography{references}
\endgroup
\end{document}

%% file: sections/introduction.tex
\section{Introduction}\label{sec:introduction}

In the large-cache regime of coded caching, a single broadcast can serve $K$ users at the same rate as it would serve
one. Consider the Maddah-Ali--Niesen (MAN) scheme~\cite{man} for a library of $N$ files and
a cache of size $M_{\mathrm{MAN}}=N(K-1)/K$ files per user. Each file is split into $K$
packets, and user $k$ stores all but the $k$th packet of every file. The server broadcasts
the XOR of the packets missing from the users' requested files. Each user has all the other
terms in the XOR and can subtract them. The resulting rate $1/K$ meets the single-user
cut-set bound $1-M/N$ at $M=M_{\mathrm{MAN}}$. Memory sharing with full caching preserves
equality for all $M\in[M_{\mathrm{MAN}},N]$.

The difficulty with private demands lies in deciding \emph{which} cached packets to subtract.
The file indices that identify these packets can reveal the other users' requests~\cite{wan}.
Even if each user requests its file privately from the server, the decoding instructions
may disclose those requests to other users. We consider the single-file, non-colluding model
of~\cite{wan},~\cite{gurjarpadhye}. Each user must recover its requested file while learning
nothing about the joint demands of the other users from its cache and the entire broadcast,
including the decoding instructions. For sufficiently large caches, demand privacy is compatible with the single-user bound.
How much cache memory is necessary to attain it? As the cache size decreases below this
threshold, how rapidly does the optimal rate rise above the bound? These questions are
particularly informative on $[M_{\mathrm{MAN}},N]$, where any excess rate measures exactly
the communication cost of demand privacy.

\subsection{Related Work}

Yu \emph{et~al.}~\cite{yu} characterized the conventional tradeoff under uncoded placement.
In the large-cache interval above, the single-user bound certifies optimality even for coded
placement. A sharper converse in this interval must exploit privacy. While index symmetry~\cite{tian} relates
demands obtained by relabeling users or files, privacy also relates observations under demands
with different numbers of distinct requests.

Wan and Caire~\cite{wan} proposed two ways to conceal requests. Their virtual-user scheme
embeds the real users' demands in a larger collection of requests. Their maximum distance
separable (MDS) coded placement treats files symmetrically in multicast transmissions and
reduces subpacketization relative to the virtual-user scheme. Gurjarpadhye
\emph{et~al.}~\cite{gurjarpadhye} showed that a virtual-user construction needs to serve only
a restricted set of demand vectors for $NK$ users. They established order optimality for
general parameters and determined the exact tradeoff for two users and $N\geq2$ files.
For two files and two users, Aravind \emph{et~al.}~\cite{aravind} also derived limits on
subpacketization for linear schemes.

At small cache sizes, Namboodiri and Rajan~\cite{namboodiri} established optimality over an
interval for $N\leq K$ using MDS coding. Lu \emph{et~al.}~\cite{lu-optimal} developed
virtual-user and MDS-based schemes and used recursive entropy inequalities to establish
additional optimality intervals and resolve several two-file cases. Their recursion provides
a way to retain constraints on a common cache across successive decoding steps. We use this
idea to obtain a bound that distinguishes nearby rates in the large-cache regime. Extensions cover multiple requests~\cite{wan},~\cite{lu-multiple}, collusion~\cite{yan},
content security~\cite{yan-security}, and cache privacy~\cite{gholami}. Schemes designed for
stronger privacy constraints can yield achievable rates here, but converses relying on those
constraints need not apply.

Table~\ref{tab:1} compares the large-cache optimality intervals for $N,K\geq3$.
Wan and Caire~\cite[Theorem~6]{wan} and Gurjarpadhye \emph{et~al.}~\cite[Theorem~5(3)]{gurjarpadhye}
gave sufficient cache sizes for attaining the single-user bound. For three files and three
users, the better of these guarantees starts at $M=12/5$, whereas the MAN scheme without
privacy attains the bound at $M=2$. A construction meeting the bound at a smaller cache size would extend the interval of
optimality by memory sharing. To determine where this extension must stop, we also need
a lower bound that rules out equality at every smaller cache size.

\begin{table}[!htbp]
\caption{COMPARISON OF OPTIMAL RESULTS IN THE LARGE-CACHE REGIME}\label{tab:1}
\centering
\newcommand{\CellStack}[1]{\begin{tabular}[c]{@{}c@{}}#1\end{tabular}}
\small
\renewcommand{\arraystretch}{1.25}
\begin{tabular*}{0.96\linewidth}{@{\extracolsep{\fill}}ccc@{}}
\toprule
\textbf{Cache-size interval} & \textbf{Optimal memory--rate tradeoff} & \textbf{Reference}\\
\midrule
$\displaystyle \left[\frac{N(NK-K)}{NK-K+1},N\right]$ & $\displaystyle R=1-\frac{M}{N}$ & \cite[Thm.~5(3)]{gurjarpadhye}\\
\addlinespace[6pt]
$\displaystyle \left[N\min\left\{\frac{2K-1}{2K},\frac{2^{K-1}}{2^{K-1}+1}\right\},N\right]$ & $\displaystyle R=1-\frac{M}{N}$ & \cite[Thm.~6]{wan}, $L=1$\\
\addlinespace[6pt]
\CellStack{$\displaystyle [M_1,N]$\\[3pt]$\displaystyle M_1=\frac{N[1+(K-1)(N-1)]}{1+K(N-1)}$} & $\displaystyle R=1-\frac{M}{N}$ & \CellStack{\textbf{This work}\\[2pt](Theorem~\ref{theorem:3})}\\
\addlinespace[6pt]
\CellStack{$\displaystyle [M_2,M_1]$\\[3pt]$\displaystyle M_2=\frac{N[1+(K-1)(N-1)+\binom{K-1}{2}(N-1)^2]}{1+K(N-1)+\binom{K}{2}(N-1)^2}$} & See~\eqref{eq:23} in Theorem~\ref{theorem:3} & \CellStack{\textbf{This work}\\[2pt](Theorem~\ref{theorem:3})}\\
\addlinespace[6pt]
\bottomrule
\end{tabular*}
\end{table}

\subsection{Main Results and Proof Ideas}

For $N,K\geq3$, we determine the minimum cache size $M_1$ at which the single-user bound
is attainable and the optimal rate on the adjacent interval $[M_2,M_1]$
(Theorem~\ref{theorem:3}). The threshold exceeds $M_{\mathrm{MAN}}$ by
$N/\{K[1+K(N-1)]\}$. Over this gap the rate penalty decreases linearly to zero.
For three files and three users, privacy raises the optimal rate at $M=2$ from $1/3$ to
$3/8$. The penalty vanishes at $M=15/7$. The optimal private rate is affine on
$[27/19,15/7]$.

\emph{Achievability.}
Returning to the MAN broadcast, a user needs only the XOR of the interfering packets.
It can cancel this aggregate without identifying the individual files. Related ideas appear
in interference alignment for index coding~\cite{maleki} and interference elimination in
caching~\cite{tianchen}. Here the challenge is to let each user compute all the required
aggregates without revealing which requests determined them. In our three-user construction,
for instance, when all users request the same file, the two unperturbed interference
combinations at user~$1$ lie in the span of its five cached requested packets. An invertible
change of basis alone cannot turn these seven rows into independent coordinates.

We group packets into layers according to the sizes of their user subsets. MDS-coded
combinations from one layer perturb the multicast packets for the layer immediately below.
In the example, they supply exactly the two missing dimensions. In general, they allow the
desired cache entries and interference combinations to form part of a basis for every demand.
The server stores each cache in an independent random basis and publishes a matrix converting
its coordinates to the required ones. Uniformity of the public matrices alone would leave
open what a receiver could infer by combining them with its cache and the broadcasts.
A separate joint-rank argument establishes privacy for that full observation.
The resulting scheme gives $K$ operating points $P_j=(M_j,R_j)$ for $N,K\geq2$
(Theorem~\ref{theorem:1}).

\emph{Converse.}
Under demands $(1,1,1)$ and $(1,2,1)$, user~$1$ must observe the same distribution of its
cache and broadcast, although user~$2$ must decode different files. As in
\cite[Lemma~4]{gurjarpadhye}, correctness lets us include the decoded file of user~$1$ in
this distributional identity. Privacy alone does not determine the joint law of the two
hypothetical broadcasts. To combine several demands, we let each of $K-2$ selected users
in turn request every file while the remaining users request a common file. The varying
user's cache and the corresponding broadcasts determine the library, while the fixed
requests supply the individual observation identities. Applying submodularity recursively
to shared caches and decoded files, following~\cite[Sec.~VI]{lu-optimal}, gives a supporting
line through $P_1$ and $P_2$ (Theorem~\ref{theorem:2}). This line strictly exceeds the
single-user bound below $M_1$ and matches memory sharing on $[M_2,M_1]$.
The two proofs address complementary aspects of the same constraint: the construction makes the
complete observation law invariant to other users' requests, whereas the converse exploits that
invariance to combine decoding requirements across different demands.

%% file: sections/system_model.tex
\section{System Model}\label{sec:system_model}

\noindent\textit{Notation.} For integers $a$ and $b$, we use $[a]$ to denote the
set $\{1,\ldots,a\}$ with $[0]=\emptyset$, and $[a:b]$ to denote the set $\{a,a+1,\ldots,b\}$ when $a\leq
b$. For a set $S$, $|S|$ denotes its cardinality. We write $W_S=(W_n:n\in S)$, where $W_{\emptyset}$ is
the empty tuple. For a finite set of matrices $\mathcal{A}$, $\Unif(\mathcal{A})$ denotes the uniform
distribution over $\mathcal{A}$. We use $\sim$ to indicate that a random variable follows a specified
distribution and $\overset{\mathrm d}{=}$ to denote equality in distribution. The symbol $\oplus$ denotes
bitwise exclusive OR (XOR), $\col(v_1,\ldots,v_m)$ denotes the column vector obtained by vertically
stacking the vectors $v_1,\ldots,v_m$, $\mathbb{F}_q$ denotes the finite field with $q$ elements, and
$\binom{a}{b}$ denotes the binomial coefficient.

We consider an $(N,K)$ coded caching system with private demands. A server holds a file library of $N$
mutually independent files $W_{[N]}=(W_1,\ldots,W_N)$ of $F$ bits each. Each file is uniformly
distributed over $\{0,1\}^F$. The server communicates with $K$ users through an error-free shared link.
Each user has a cache of size $MF$ bits, where $M\in[0,N]$. The system operates in the following two
phases.

\noindent\textit{1)}~\textbf{Placement Phase:} Before the demands are revealed, the server generates private randomness $P$, independently of the file library and subsequent demands. The realization of $P$ is not directly disclosed to any user. For each user $k\in[K]=\{1,\ldots,K\}$, the server constructs the cache content
\begin{equation}\label{eq:1}
Z_k=\phi_k(W_{[N]},P),
\end{equation}
where $\phi_k$ is a publicly known placement function. The cache content $Z_k$ can be represented using
at most $MF$ bits.

\noindent\textit{2)}~\textbf{Delivery Phase:} Each user $k\in[K]$ privately informs the server of its
demand $D_k\in[N]$. Let $D=(D_1,\ldots,D_K)$ denote the random demand vector, and let
$d=(d_1,\ldots,d_K)\in[N]^K$ denote a realization of $D$. The demands are independent and uniformly
distributed over $[N]$, and are independent of $W_{[N]}$ and $P$. By~\eqref{eq:1}, they are also
independent of the caches. After receiving the users' demands through private links, the server
broadcasts the complete transmission
\begin{equation}\label{eq:2}
X_D=\psi(W_{[N]},D,P),
\end{equation}
where $\psi$ is a publicly known delivery function. Its maximum length over all possible demands is at
most $R_F F$ bits, where $R_F$ denotes the normalized transmission rate at file size $F$. For a fixed
demand $d$, write $X_d=\psi(W_{[N]},d,P)$, also denoted by $X^d$ when describing the construction, so
$X_D=X^D$. When several fixed-demand transmissions appear in the same joint entropy, they are evaluated
on the same realization of $(W_{[N]},P)$.

We use fixed-length binary representations for caches and broadcasts. A variable-length string of at most
$L_{\max}$ bits can be encoded injectively in $L_{\max}+1$ bits by appending a one followed by zero
padding. The normalized overhead is at most $\frac{1}{F}$, which vanishes as $F\to\infty$.

All entropies are measured in bits. The complete observation of user $k$ comprises its cache and the
entire broadcast, along with its own demand. Fixed public code parameters can be included without
changing the information quantities. Any demand-dependent public decoding information is included in
$X_D$.

For each $k\in[K]$, user $k$ must recover $W_{D_k}$ from $(Z_k,X_D,D_k)$ without learning the other
users' demands $D_{[K]\setminus\{k\}}$. Users do not collude. Thus every $(N,K,M,R)$-private coded
caching scheme must satisfy
\begin{subequations}
\begin{align}
H(W_{D_k}\mid Z_k,X_D,D_k)&=0,\label{eq:3a}\\
I(D_{[K]\setminus\{k\}};Z_k,X_D\mid D_k)&=0.\label{eq:3b}
\end{align}
\end{subequations}

A memory--rate pair $(M,R)$ is achievable if there exists a sequence of schemes satisfying the
correctness, privacy, and cache-size constraints at every file size in the sequence, for which
\[
\limsup_{F\to\infty}R_F\leq R.
\]

The optimal memory--rate tradeoff is defined as
\begin{equation}\label{eq:4}
R_{N,K}^{*p}(M)=\inf\{R:(M,R)\text{ is achievable}\}.
\end{equation}

%% file: sections/main_results.tex
\section{Main Results}\label{sec:main_results}

Subsection~III-A presents the proposed scheme and illustrates placement, delivery, and decoding for
three files and three users. Subsection~III-B gives a converse bound for $N,K\geq 3$.
Subsection~III-C combines the achievable memory--rate pairs with the converse bounds to characterize
the optimal tradeoff in the large-cache regime. Subsection~III-D compares these results numerically
with existing schemes and bounds.

\subsection{A Layered Scheme Based on MDS Coding and Random Invertible Linear Transformations}

The MDS-based scheme in~\cite{wan} employs MDS-coded cache placement to generate multicast messages that
are symmetric with respect to the library files. Gurjarpadhye \emph{et~al.}~\cite{gurjarpadhye} construct
a virtual-user-based scheme from a non-private coded caching scheme with restricted demands. Lu \emph{et
al.}~\cite{lu-optimal} propose an MDS-code-based scheme for $N\leq K$, using random permutations and
encrypted auxiliary information. Motivated by these constructions, we propose a layered scheme based on
MDS coding and random invertible linear transformations.
A distinctive feature of our construction is the use of MDS-coded perturbations across adjacent
layers to ensure the rank conditions required for interference elimination.

\statement{Theorem}{theorem} For the $(N,K)$ demand-private coded caching problem
satisfying~\eqref{eq:3a} and~\eqref{eq:3b}, where $N,K\geq2$, the lower convex envelope of $(N,0)$ and
$P_j(N,K)=(M_j,R_j)$, $j=1,\ldots,K$, is achievable, where
\begin{equation}\label{eq:5}
M_j = \frac{N\sum_{i=0}^{j}\binom{K-1}{i}(N-1)^i} {\sum_{i=0}^{j}\binom{K}{i}(N-1)^i},
\end{equation}
\begin{equation}\label{eq:6}
R_j = \frac{(N-1)\sum_{i=0}^{j-1}\binom{K}{i}(N-1)^i} {\sum_{i=0}^{j}\binom{K}{i}(N-1)^i}.
\end{equation}

The proposed scheme operates as follows. Each file $W_n$ is partitioned into independent packets
$w_{n,S}^{(l)}$, indexed by file labels $n\in[N]$, user-subset labels $S\subseteq[K]$ satisfying
$a_{|S|}>0$, and packet labels $l\in[a_{|S|}]$. For a given layer parameter $j$, the multiplicity $a_s$
is $(N-1)^{K-s}$ for $K-j\le s\le K$ and zero for $0\le s<K-j$, as in~\eqref{eq:24}. Packets with
user-subset labels of the same cardinality form one layer. For $j\in[K]$, each file contains $j+1$
layers, corresponding to subset cardinalities $K-j,K-j+1,\ldots,K$. One layer generates MDS-coded
perturbations for delivery in the layer below. For an eligible label of size $s$, reserving the $a_s$
coordinates of the requested file leaves $(N-1)a_s$ coordinates. Matching this number to the
$a_{s-1}$ interference outputs makes the corresponding MDS submatrix square and invertible. This
dimension matching motivates the multiplicity relation in the construction.

During placement, for each user $k$, the server collects all packets from files $W_n$, $n\in[N]$, whose
labels contain $k$, and arranges them in a fixed public order to form the pre-transformation cache vector
$\widetilde{Z}_k$. The actual cache is
\begin{equation}\label{eq:7}
Z_k=T_k\widetilde{Z}_k,
\end{equation}
where $T_k$ is drawn uniformly from the group of invertible matrices of the appropriate dimension over
$\mathbb{F}_q$ and is not directly disclosed to the users.

For each nonempty subset $S\subseteq[K]$ with $a_{|S|-1}>0$ and each $\ell\in[a_{|S|-1}]$, the server
broadcasts $X_{S,\ell}$. This multicast packet is the XOR of the missing requested packets
$w_{d_k,S\setminus\{k\}}^{(\ell)}$, $k\in S$, and an MDS-coded perturbation packet $N_{S,\ell}$. Here $d$
is the realized demand vector, and each requested packet has index $l=\ell$. The perturbations are
generated using a public Vandermonde matrix
\[
H_{|S|-1}\in \mathbb{F}_q^{a_{|S|-1}\times Na_{|S|}}.
\]

Its columns are grouped into $N$ blocks, one for each file, and any $a_{|S|-1}$ columns are linearly
independent. For each user $k$, the server chooses an invertible change-of-basis matrix $\Gamma_k(d)$ and
broadcasts
\[
J_k^d=\Gamma_k(d)T_k^{-1}.
\]

By multiplying its cache content $Z_k$ by the public decoding matrix $J_k^d$, user $k$ obtains the
vector $U_{k,d_k}$ of cached requested packets and the complete interference packets $Y_{k,S,\ell}$
for all multicast groups $S$ containing $k$. Each $Y_{k,S,\ell}$ consists of all terms in
$X_{S,\ell}$ except the desired packet $w_{d_k,S\setminus\{k\}}^{(\ell)}$. User $k$ then recovers
each missing requested packet by computing
\[
X_{S,\ell}\oplus Y_{k,S,\ell}=w_{d_k,S\setminus\{k\}}^{(\ell)}.
\]
Together with the cached requested packets in $U_{k,d_k}$, these recovered packets enable user $k$
to reconstruct $W_{d_k}$ without knowledge of the other users' demands or the secret transformation
matrix $T_k$.
As shown in Appendix~A, the coefficient rows associated with $U_{k,d_k}$ and the complete interference packets $Y_{k,S,\ell}$, expressed with respect to $\widetilde{Z}_k$, are linearly independent and can be extended to form an invertible matrix $\Gamma_k(d)$. The detailed construction and proof for general $N,K,j$ are given in
Section~IV.

\statement{Example}{example} \textit{Three Files and Three Users}\nopagebreak[4]

Consider $N=K=3$ and $j=1$. The achievable memory--rate pair is
\[
(M,R)=\left(\frac{15}{7},\frac{2}{7}\right).
\]

Work over a finite field $\mathbb{F}_q$ of characteristic two, with $q=2^m$ and $m\geq2$. Choose $F$ to
be a multiple of $7\log_2 q$. For $n\in[3]$, the packet labels satisfy $S\subseteq[3]$ and $|S|\geq2$.
When $|S|=3$, the packet index is omitted; when $|S|=2$, $l\in[2]$. Each file is divided into seven
independent packets of $\frac{F}{7}$ bits each:
\begin{equation}\label{eq:8}
W_n=\big(w_{n,[3]}, w_{n,\{1,2\}}^{(1)},w_{n,\{1,2\}}^{(2)}, w_{n,\{1,3\}}^{(1)},w_{n,\{1,3\}}^{(2)}, w_{n,\{2,3\}}^{(1)},w_{n,\{2,3\}}^{(2)}\big).
\end{equation}

For $S\in\{\{1,2\},\{1,3\},\{2,3\}\}$, define
\[
w_S=\big(w_{1,S}^{(1)},w_{1,S}^{(2)}, w_{2,S}^{(1)},w_{2,S}^{(2)}, w_{3,S}^{(1)},w_{3,S}^{(2)}\big)^{\mathsf{T}},
\]
and define
\[
w_{[3]}= \big(w_{1,[3]},w_{2,[3]}, w_{3,[3]}\big)^{\mathsf{T}}.
\]

The pre-transformation cache vectors are
\begin{equation}\label{eq:9}
\begin{aligned}
  \widetilde{Z}_1&=(w_{[3]}^{\mathsf{T}}, w_{\{1,2\}}^{\mathsf{T}},w_{\{1,3\}}^{\mathsf{T}})^{\mathsf{T}},\\[2pt]
  \widetilde{Z}_2&=(w_{[3]}^{\mathsf{T}}, w_{\{1,2\}}^{\mathsf{T}},w_{\{2,3\}}^{\mathsf{T}})^{\mathsf{T}},\\[2pt]
  \widetilde{Z}_3&=(w_{[3]}^{\mathsf{T}}, w_{\{1,3\}}^{\mathsf{T}},w_{\{2,3\}}^{\mathsf{T}})^{\mathsf{T}}.
\end{aligned}
\end{equation}

The cache contents are
\begin{equation}\label{eq:10}
Z_1=T_1\widetilde{Z}_1,\quad Z_2=T_2\widetilde{Z}_2,\quad Z_3=T_3\widetilde{Z}_3.
\end{equation}

The matrices $T_1,T_2,T_3$ are independently and uniformly drawn from $\GL(15,q)$, independently of the
files and demands, and are not directly disclosed to the users. Each user stores 15 coded packets, giving $M=\frac{15}{7}$.
The pre-transformation cache vector $\widetilde{Z}_k$ contains five of the seven packets of its requested
file, leaving two packets to be recovered through delivery. Table~\ref{tab:2} lists the requested packets for each
user.

\begin{table}[!ht]
\caption{CACHED AND MISSING REQUESTED PACKETS IN EXAMPLE 1}\label{tab:2}
\centering
\normalsize
\renewcommand{\arraystretch}{1.25}
\begin{tabular*}{0.96\linewidth}{@{\extracolsep{\fill}}ccc@{}}
\toprule
\textbf{User} & \textbf{Cached requested column $U_{k,d_k}$} & \textbf{Missing packets}\\
\midrule
$k=1$ & $\col(w_{d_1,[3]},p_{1,\{1,2\}},p_{1,\{1,3\}})$ & $p_{1,\{2,3\}}$\\
\addlinespace[3pt]
$k=2$ & $\col(w_{d_2,[3]},p_{2,\{1,2\}},p_{2,\{2,3\}})$ & $p_{2,\{1,3\}}$\\
\addlinespace[3pt]
$k=3$ & $\col(w_{d_3,[3]},p_{3,\{1,3\}},p_{3,\{2,3\}})$ & $p_{3,\{1,2\}}$\\
\addlinespace[3pt]
\bottomrule
\end{tabular*}
\par\smallskip\footnotesize Here $p_{k,S}=(w_{d_k,S}^{(1)},w_{d_k,S}^{(2)})^{\mathsf{T}}$ for $|S|=2$.
\end{table}

For a demand realization $d=(d_1,d_2,d_3)$, only $S=\{1,2,3\}$ satisfies $a_{|S|-1}>0$. The server
broadcasts two multicast packets:
\begin{equation}\label{eq:11}
\begin{aligned}
  X_{[3],1} &=N_{[3],1}\oplus w_{d_1,\{2,3\}}^{(1)}\oplus w_{d_2,\{1,3\}}^{(1)}\oplus w_{d_3,\{1,2\}}^{(1)},\\
  X_{[3],2} &=N_{[3],2}\oplus w_{d_1,\{2,3\}}^{(2)}\oplus w_{d_2,\{1,3\}}^{(2)}\oplus w_{d_3,\{1,2\}}^{(2)}.
\end{aligned}
\end{equation}

The complete transmission is
\begin{equation}\label{eq:12}
X^d=(X_{[3],1},X_{[3],2}, J_1^d,J_2^d,J_3^d).
\end{equation}

Choose three distinct evaluation points $\alpha_1,\alpha_2,\alpha_3\in \mathbb{F}_q$ and let
\begin{equation}\label{eq:13}
\begin{bmatrix} N_{[3],1}\\N_{[3],2} \end{bmatrix} = H w_{[3]},\qquad H=\begin{bmatrix}1&1&1\\\alpha_1&\alpha_2&\alpha_3\end{bmatrix}.
\end{equation}

Any two columns of $H$ are linearly independent.

For user $k$, the complete interference packets are obtained by removing the desired packet from the
corresponding multicast packet. For example,
\begin{equation}\label{eq:14}
\begin{aligned}
  Y_{1,[3],1} &=N_{[3],1}\oplus w_{d_2,\{1,3\}}^{(1)}\oplus w_{d_3,\{1,2\}}^{(1)},\\
  Y_{1,[3],2} &=N_{[3],2}\oplus w_{d_2,\{1,3\}}^{(2)}\oplus w_{d_3,\{1,2\}}^{(2)}.
\end{aligned}
\end{equation}

Table~\ref{tab:3} gives all three users' interference expressions and missing packets.

\begin{table}[!ht]
\caption{INTERFERENCE AND MISSING PACKETS IN EXAMPLE 1}\label{tab:3}
\centering
\normalsize
\renewcommand{\arraystretch}{1.25}
\begin{tabular*}{0.96\linewidth}{@{\extracolsep{\fill}}ccc@{}}
\toprule
\textbf{User} & \textbf{Complete interference packet $Y_{k,[3],\ell}$} & \textbf{Missing requested packet}\\
\midrule
$k=1$ & $N_{[3],\ell}\oplus w_{d_2,\{1,3\}}^{(\ell)}\oplus w_{d_3,\{1,2\}}^{(\ell)}$ & $w_{d_1,\{2,3\}}^{(\ell)}$\\
\addlinespace[3pt]
$k=2$ & $N_{[3],\ell}\oplus w_{d_1,\{2,3\}}^{(\ell)}\oplus w_{d_3,\{1,2\}}^{(\ell)}$ & $w_{d_2,\{1,3\}}^{(\ell)}$\\
\addlinespace[3pt]
$k=3$ & $N_{[3],\ell}\oplus w_{d_1,\{2,3\}}^{(\ell)}\oplus w_{d_2,\{1,3\}}^{(\ell)}$ & $w_{d_3,\{1,2\}}^{(\ell)}$\\
\addlinespace[3pt]
\bottomrule
\end{tabular*}
\par\smallskip\footnotesize Each row applies to both $\ell=1$ and $\ell=2$.
\end{table}

The public decoding matrices satisfy
\begin{equation}\label{eq:15}
J_k^d=\Gamma_k(d)T_k^{-1},\qquad k\in[3],
\end{equation}
where $\Gamma_k(d)$ is an invertible change-of-basis matrix chosen so that
\begin{equation}\label{eq:16}
J_k^d Z_k=\Gamma_k(d)\widetilde{Z}_k =\col\big(U_{k,d_k}, Y_{k,[3],1},Y_{k,[3],2},V_k\big).
\end{equation}

Here $U_{k,d_k}$ contains the five cached packets of the requested file, and $V_k$ consists of eight
cached packets of non-requested files with labels of cardinality two, used only to complete the basis.
The two interference rows restricted to the two non-requested file coordinates with label $[3]$ form the
corresponding $2\times2$ submatrix of $H$. Neither $U_{k,d_k}$ nor $V_k$ uses these coordinates. Since
the submatrix is invertible and the other $5+8$ rows are distinct coordinate rows, the full basis has
rank 15. Its order is prescribed publicly, and the coefficient matrix $\Gamma_k(d)$ depends on the demand
and public construction parameters, independently of the realized library and $T_1,T_2,T_3$.

\begin{samepage}
\remarktitle{Role of the MDS-coded perturbations} Without the MDS-coded perturbations $N_{S,\ell}$, when all users request the same file, as in the
case of $d=(1,1,1)$, the interference packets for user $1$ would be
\[
\widetilde{Y}_{1,[3],\ell} =w_{1,\{1,3\}}^{(\ell)}\oplus w_{1,\{1,2\}}^{(\ell)},\quad \ell\in[2].
\]

For each $\ell\in[2]$, both summands are entries of $U_{1,1}$. Hence, the two interference coefficient rows lie in the span of the five coefficient rows associated with $U_{1,1}$, and the seven rows have rank five. The perturbations from the adjacent layer
make the required rows linearly independent for every demand realization.

\end{samepage}

\noindent\textbf{Correctness.} User $k$ obtains $U_{k,d_k}$ and the interference packets from $J_k^dZ_k$.
User $k$ recovers the missing packets by
\begin{equation}\label{eq:17}
\begin{aligned}
  X_{[3],1}\oplus Y_{k,[3],1} &=w_{d_k,[3]\setminus\{k\}}^{(1)},\\
  X_{[3],2}\oplus Y_{k,[3],2} &=w_{d_k,[3]\setminus\{k\}}^{(2)}.
\end{aligned}
\end{equation}

Thus user $k$ reconstructs all seven packets of $W_{d_k}$ using only $Z_k,X^d,d_k$.

\noindent\textbf{Privacy.} The matrices $T_1,T_2,T_3$ are independent and uniform on $\GL(15,q)$. For
fixed $d$, the map $T_k\mapsto\Gamma_k(d)T_k^{-1}$ is a bijection on this group. Hence the public
decoding matrices are mutually independent and uniform, and their tuple is independent of the library.
Conditional on $D=d$ and a fixed tuple of decoding matrices, the cache $Z_k$ has the same coefficient row
space as $\widetilde{Z}_k$, of dimension 15. Modulo this space, the two multicast packets contribute two
additional independent rows, corresponding to the two missing requested packets. The resulting linear map
has rank 17. After conditioning on $D=d$ and $J_D=b$, the library is still uniform, where
$J_D=(J_1^D,J_2^D,J_3^D)$. Each valid cache and multicast tuple therefore has conditional probability
$2^{-17F/7}$. Also, $\Pr(J_D=b\mid D=d)=|\GL(15,q)|^{-3}$. Consequently, for each $b\in\GL(15,q)^3$ and
all packet tuples $z,x_1,x_2$ of the prescribed lengths,
\begin{equation}\label{eq:18}
\Pr\big(J_D=b,Z_k=z,X_{[3],1}=x_1,   X_{[3],2}=x_2\mid D=d\big) =|\GL(15,q)|^{-3}2^{-17F/7}.
\end{equation}

The support and the right-hand side are independent of $d$. Since the event specifies the cache and the
whole broadcast,~\eqref{eq:18} yields $I(D_{[3]\setminus\{k\}};Z_k,X_D\mid D_k)=0$. In particular,
observing the basis-completion component $V_k$ cannot change this conclusion, since it is a function of
$Z_k$ and $J_k^D$.

The two multicast packets contain $2F/7$ bits in total, while the three public decoding matrices require
at most $675\log_2q$ additional bits, where $q$ is a fixed finite field size. Consequently,
\begin{equation}\label{eq:19}
R_F\leq\frac{2}{7}+\frac{675\log_2q}{F}.
\end{equation}

Letting $F\to\infty$ gives $R=\frac{2}{7}$, establishing the achievable pair
$(\frac{15}{7},\frac{2}{7})$.

\remarktitle{Performance comparison and optimality} For $N=K=3$, the lower convex envelope of the
achievable pairs in Wan and Caire~\cite[Theorem~4]{wan} gives rate $\frac{19}{56}$ at $M=\frac{15}{7}$,
whereas the present scheme achieves $\frac{2}{7}$. The latter meets the single-user cut-set bound
$M+NR\ge N$. Memory sharing with $(3,0)$ therefore gives
\[
R_{3,3}^{*p}(M)=1-\frac{M}{3},\qquad \frac{15}{7}\leq M\leq3.
\]

\subsection{\texorpdfstring{Converse Bounds for $N,K\geq3$}{Converse Bounds for N, K >= 3}}

We derive a converse bound from the correctness and demand-privacy constraints.

\statement{Theorem}{theorem} For the $(N,K)$ demand-private coded caching problem, where $N,K\geq3$, with
$0\leq M\leq N$ and $R\geq0$, every achievable memory--rate pair satisfies
\begin{equation}\label{eq:20}
K[2+(K+1)(N-1)]M +N(K-1)[2+K(N-1)]R   \geq N[2K+(K-1)(K+2)(N-1)].
\end{equation}

The proof in Section~V draws on the induction and recursion techniques in~\cite[Sec.~VI]{lu-optimal}
and the equality of conditional distributions in~\cite[Lemma~4]{gurjarpadhye}. For each of $K-2$
selected users, we consider $N$ demand vectors in which that user requests each file in turn and the
other $K-1$ users request $W_1$. Correctness, demand privacy, and symmetry relate the resulting
joint entropies. We then use monotonicity and submodularity to derive~\eqref{eq:20}. For $N=K=3$,
the bound becomes
\[
5M+8R\ge13.
\]

For $N,K\geq3$, the lower bound on $R$ in~\eqref{eq:20} is strictly above the single-user cut-set bound
$M+NR\ge N$ for $M<M_1$.

\subsection{Optimal Memory--Rate Tradeoff in the Large-Cache Regime}

Setting $j=1$ and $j=2$ in Theorem~\ref{theorem:1} gives the memory--rate pairs $P_1(N,K)$ and
$P_2(N,K)$, respectively. Both meet~\eqref{eq:20} with equality. The points $P_1(N,K)$ and $(N,0)$
also meet the single-user cut-set bound. Memory sharing between these pairs yields the following
result.

\statement{Theorem}{theorem} For the $(N,K)$ demand-private coded caching problem, where $N,K\geq3$,
define
\begin{equation}\label{eq:21}
M_1=\frac{N[1+(K-1)(N-1)]}{1+K(N-1)},
\end{equation}
\begin{equation}\label{eq:22}
M_2=\frac{N[1+(K-1)(N-1)+\binom{K-1}{2}(N-1)^2]} {1+K(N-1)+\binom{K}{2}(N-1)^2}.
\end{equation}

For $M_2\leq M\leq N$, the optimal memory--rate tradeoff is
\begin{equation}\label{eq:23}
R_{N,K}^{*p}(M)= \begin{cases} \displaystyle \frac{N[2K+(K-1)(K+2)(N-1)] -K[2+(K+1)(N-1)]M} {N(K-1)[2+K(N-1)]}, & M_2\leq M\leq M_1,\\[1.2ex] 1-\dfrac{M}{N},&M_1<M\leq N. \end{cases}
\end{equation}

\noindent\textit{Proof.} Let $x=N-1$, $Q_1=1+Kx$, and $Q_2=Q_1+\binom{K}{2}x^2$. Theorem~\ref{theorem:1} gives
$R_1=x/Q_1$ and $R_2=xQ_1/Q_2$, with $M_1$ and $M_2$ as in~\eqref{eq:21} and~\eqref{eq:22}. In
particular,
\[
\begin{aligned}
  N-M_1 &= \frac{Nx}{Q_1}>0,\\
  M_1-M_2 &= \frac{N(K-1)x^2(1+Kx/2)}{Q_1Q_2}>0.
\end{aligned}
\]

Hence $0<M_2<M_1<N$ for $N,K\geq3$.

Fix user 1. For each $n\in[N]$, let $d^{(n)}=(n,1,\ldots,1)$. These $N$ valid demand vectors use the same
library and server randomness, so the cache $Z_1$ is common to all of them. By~\eqref{eq:3a}, user 1 can
recover $W_n$ from $Z_1$ and $X_{d^{(n)}}$. Hence the cache and the $N$ transmissions together determine
$W_{[N]}$. File independence, correctness, and subadditivity give
\[
\begin{aligned}
  NF&=H(W_{[N]})\le H\big(Z_1,(X_{d^{(n)}})_{n=1}^N\big)\\
  &\le H(Z_1)+\sum_{n=1}^N H(X_{d^{(n)}})\le MF+NR_F F.
\end{aligned}
\]

Dividing by $F$ and using $\limsup_{F\to\infty}R_F\le R$ gives the single-user cut-set bound $M+NR\ge N$,
also obtained by setting $s=1$ in~\cite[Theorem~2]{man}. Substituting $M_1$ and $R_1$ gives $M_1+NR_1=N$.

Write~\eqref{eq:20} as $aM+bR\ge c$. Substituting the two achievable points gives
\[
\begin{aligned}
  aN[1+(K-1)x]+bx &= cQ_1,\\
  aN[1+(K-1)x+\tbinom{K-1}{2}x^2]+bxQ_1 &= cQ_2.
\end{aligned}
\]

Thus $aM_1+bR_1=aM_2+bR_2=c$. Since $b>0$ and $b-Na=-2N(1+Kx)$, the gap between the two lower bounds is
\[
\frac{c-aM}{b}-\left(1-\frac{M}{N}\right) =\frac{2(1+Kx)}{b}(M_1-M).
\]

The converse bound is therefore the stronger of the two for $M<M_1$, and the cut-set bound is stronger
for $M>M_1$. They agree at $M_1$.

For $M\in[M_2,M_1]$, memory sharing between $P_2$ and $P_1$ attains $(c-aM)/b$. For $M\in[M_1,N]$, memory
sharing between $P_1$ and $(N,0)$ attains $1-\frac{M}{N}$. In each case, allocate fractions of each file
to the two endpoint schemes. The cache sizes and transmission lengths add. To verify privacy, partition
each uniform file into two disjoint bit blocks with fixed lengths, independently of the demand. The two
sublibraries are independent since the files are independent and uniform. Use independent server
randomness for the two schemes, also independent of the library and demands. In particular, two layered
schemes draw separate families of secret matrices, even when their field parameters coincide. The
full-library caching scheme uses no server randomness and transmits nothing.

For user $k$, let $O_{k,t}=(Z_{k,t},X_{D,t})$ for $t\in\{1,2\}$, where $X_{D,t}$ includes the entire
broadcast of scheme $t$, including all its public decoding matrices. Let $C$ collect the public split,
field and evaluation parameters, and ordering conventions. These are fixed before the demand and require
no shared random seed. Let $O_k=(C,O_{k,1},O_{k,2})$. The complete observation of user $k$ is
then $(O_k,D_k)$. Given $D=d$, each $O_{k,t}$
is a function of its own sublibrary and server randomness, with $C$ fixed. The two input pairs are
independent conditional on $D=d$, since they are independent of each other and jointly independent of
$D$. Hence
\[
\Pr(O_{k,1}=o_1,O_{k,2}=o_2\mid D=d) =\prod_{t=1}^2\Pr(O_{k,t}=o_t\mid D=d).
\]

Since each component scheme satisfies~\eqref{eq:3b}, the conditional distribution of $O_{k,t}$ given
$D=d$ depends on $d$ only through $d_k$, for $t\in\{1,2\}$. The same therefore holds for the joint
distribution of $O_{k,1}$ and $O_{k,2}$ given $D=d$. \mbox{Since $C$ is fixed, we have}
\[
I(D_{[K]\setminus\{k\}};O_k\mid D_k)=0.
\]

Rational splits give the corresponding points on each segment. Any interior cache size is
approached from below by such splits, respecting the cache budget at every file size. Each achievable
segment meets its corresponding lower bound throughout the interval, including the
endpoints.\hfill\(\square\)

For $N,K\geq 3$, $M_1$ lies below the left endpoints of the intervals established
in~\cite[Theorem~6]{wan} and~\cite[Theorem~5(3)]{gurjarpadhye}. Theorem~\ref{theorem:3} identifies
$M_1$ as the smallest cache size at which the single-user cut-set bound is attainable and gives the
exact tradeoff for $M_2\leq M\leq M_1$.

\begin{samepage}
\remarktitle{Optimality for $N=K=3$} The converse bound in~\eqref{eq:20} reduces to $5M+8R\geq 13$. Both achievable memory--rate pairs
\[
P_1=\left(\frac{15}{7},\frac{2}{7}\right)
\quad\text{and}\quad
P_2=\left(\frac{27}{19},\frac{14}{19}\right)
\]
satisfy $5M+8R=13$. Memory sharing between them is therefore optimal on
$\left[\frac{27}{19},\frac{15}{7}\right]$. Together with Remark~\ref{remark:2}, this gives the exact
tradeoff on $\left[\frac{27}{19},3\right]$.
\end{samepage}

\remarktitle{Rate penalty of demand privacy}
Let $R_{N,K}^{*}(M)$ denote the optimal rate without demand privacy and set
$\Delta_{\mathrm p}(M)=R_{N,K}^{*p}(M)-R_{N,K}^{*}(M)$.
For $M_{\mathrm{MAN}}=N(K-1)/K\leq M\leq N$, the MAN scheme with memory sharing and the
single-user bound give $R_{N,K}^{*}(M)=1-M/N$~\cite{man}. For $N,K\geq3$, direct comparison
in~\eqref{eq:21} and~\eqref{eq:22} gives
\[
M_2<M_{\mathrm{MAN}}<M_1,\qquad
M_1-M_{\mathrm{MAN}}=\frac{N}{K[1+K(N-1)]}.
\]
Subtracting the non-private rate from~\eqref{eq:23} yields
\[
\Delta_{\mathrm p}(M)=
\begin{cases}
\displaystyle\frac{2[1+K(N-1)]}{N(K-1)[2+K(N-1)]}(M_1-M),
& M_{\mathrm{MAN}}\leq M<M_1,\\[1ex]
0,& M_1\leq M\leq N.
\end{cases}
\]
In particular, $\Delta_{\mathrm p}(M_{\mathrm{MAN}})=2/\{K(K-1)[2+K(N-1)]\}$.
For fixed $N$, the distance from the MAN point to the threshold is $\Theta(K^{-2})$ in
cache size, and the rate penalty at the MAN point is $\Theta(K^{-3})$.
For $N=K=3$, the penalty at $M=2$ is $1/24$. Below $M_{\mathrm{MAN}}$, a gap to the
single-user bound alone does not establish a penalty relative to the non-private optimum.

\subsection{Numerical Comparisons}

\begin{figure}[!p]
\centering
\includegraphics[height=.286\textheight]{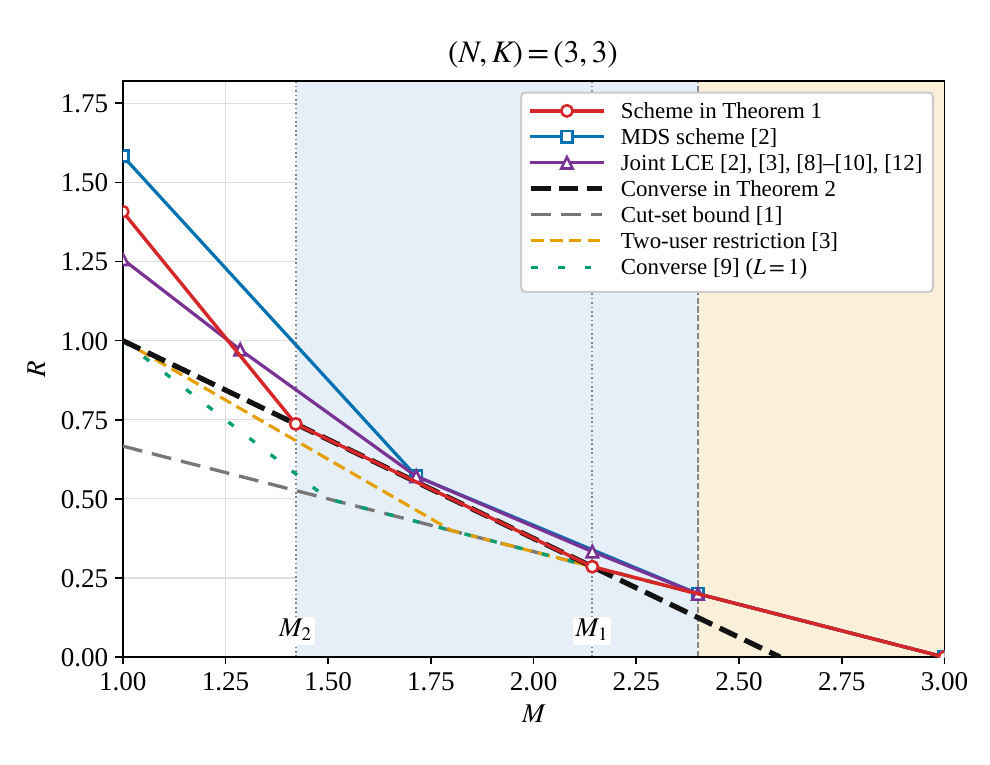}\par
{\small (a)}\par\medskip
\includegraphics[height=.286\textheight]{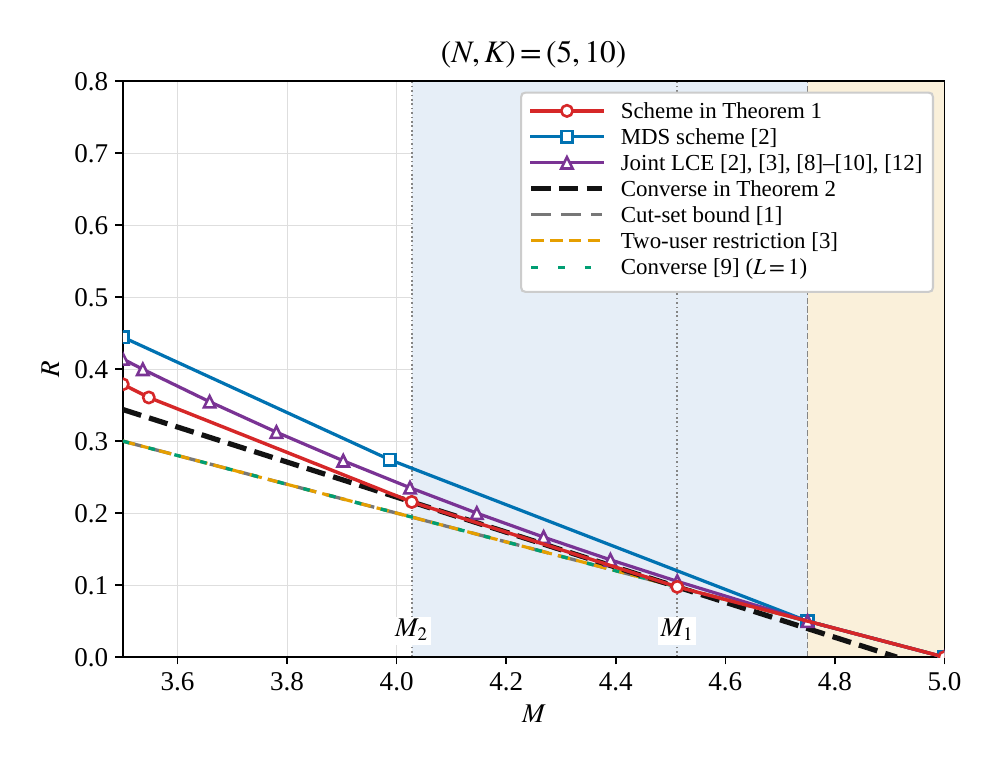}\par
{\small (b)}\par\medskip
\includegraphics[height=.286\textheight]{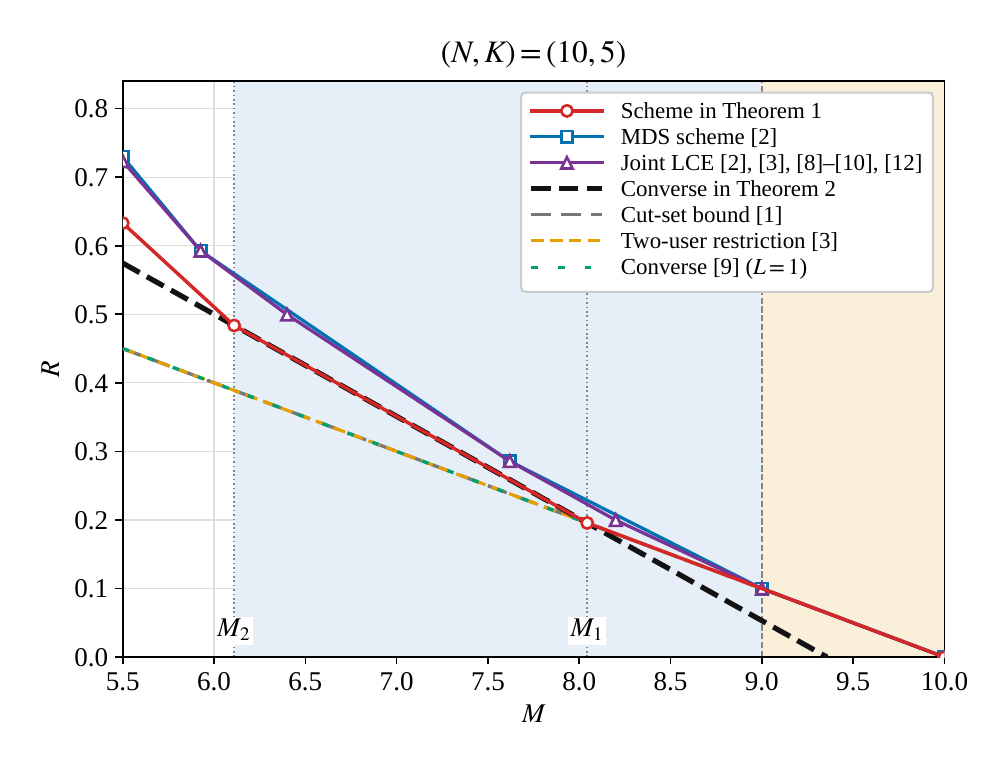}\par
{\small (c)}\par
\caption{Comparison of achievable rates and converse bounds in the large-cache regime. Panels (a), (b), and (c) correspond to $(N,K)=(3,3)$, $(5,10)$, and $(10,5)$, respectively.}\label{fig:comparison}
\end{figure}

We compare the achievable rates and converse bound in Theorems 1 and 2 with existing results for the
demand-private coded caching model. Figs.~\ref{fig:comparison}(a)--\ref{fig:comparison}(c) show $(N,K)=(3,3),(5,10),(10,5)$ over cache-size
intervals $[1,3]$, $[3.5,5]$, and $[5.5,10]$, respectively. The blue shaded areas indicate the additional
optimality intervals established here, and the yellow shaded areas indicate intervals previously
established in~\cite[Theorem~6]{wan}. The red solid curve with circles is the achievable rate in
Theorem~\ref{theorem:1}; the blue solid curve with squares is the MDS-based scheme in~\cite[Theorem~4]{wan}; and the
purple curve with triangles is the lower convex envelope (LCE) of the combined memory--rate pairs
in~\cite[Theorem~4]{wan},~\cite[Theorems
2--4]{gurjarpadhye},~\cite[Theorem~1]{lu-multiple},~\cite[Theorem~1]{yan},~\cite[Corollary~1]{gholami},
and~\cite[Theorem~1 and, for $N\leq K$, Theorem~3]{lu-optimal}. We use $L=1$ for multiple demands and
single-file retrieval for the privacy key scheme. The black dashed line is the converse in Theorem~\ref{theorem:2}. The
gray, orange, and green dashed lines represent, respectively, the cut-set bound in~\cite[Theorem~2]{man},
the two-user-restricted converse in~\cite[Theorem~6]{gurjarpadhye}, and the converse
in~\cite[Theorem~2]{lu-multiple} with $L=1$.

For $(N,K)=(3,3)$ and $M=\frac{15}{7}$, the proposed scheme achieves $R=\frac{2}{7}$, whereas the joint
lower convex envelope of the compared existing schemes gives $R=\frac{1}{3}$. The latter point follows
directly from~\cite[Theorem~2]{gurjarpadhye} with $r=5$. By contrast, memory sharing between
$(\frac{12}{7},\frac{4}{7})$ and $(\frac{12}{5},\frac{1}{5})$ in~\cite[Theorem~4]{wan} gives
$\frac{19}{56}$ at this cache size. The new converse matches the proposed achievable rates for $M_2\leq
M\leq M_1$ and rules out attaining the single-user cut-set bound for $M<M_1$. Theorem~\ref{theorem:3} gives the
following intervals. For $(3,3)$, the cut-set-optimal interval is extended from $[2.4,3]$ to
approximately $[2.143,3]$, with an additional optimal segment down to approximately $1.421$; for
$(5,10)$, the corresponding intervals are approximately $[4.512,5]$ and $[4.028,4.512]$; and for
$(10,5)$, they are approximately $[8.043,10]$ and $[6.110,8.043]$. Outside the interval $[M_2,N]$, the plotted achievable envelope and converse are bounds, not a characterization of the optimal tradeoff.

%% file: sections/achievability.tex
\section{Proof of Achievable Schemes}\label{sec:achievability}

In this section, we prove Theorem~\ref{theorem:1} by extending Example~\ref{example:1} to arbitrary $N,K\geq2$ and $j\in[K]$.

\subsection{Placement Phase}

Each file $W_n$, $n\in[N]$, is partitioned into independent packets $w_{n,S}^{(l)}$, where
$S\subseteq[K]$, $a_{|S|}>0$, and $l\in[a_{|S|}]$. The packet multiplicities are defined by
\begin{equation}\label{eq:24}
a_{|S|}= \begin{cases} 0, & 0\leq |S|<K-j,\\
  (N-1)^{K-|S|}, & K-j\leq |S|\leq K. \end{cases}
\end{equation}

Throughout, $a_s$ is indexed by $0\le s\le K$. For each file, every user-subset label $S$ satisfying
$K-j\leq |S|\leq K$ indexes $a_{|S|}$ packets. There are $\binom{K}{|S|}$ labels of cardinality $|S|$.
Thus, the total number of packets $w_j$ in each file $W_n$ is
\begin{equation}\label{eq:25}
w_j =\sum_{|S|=K-j}^{K}\binom{K}{|S|}a_{|S|} =\sum_{|S|=K-j}^{K}\binom{K}{|S|}(N-1)^{K-|S|} =\sum_{i=0}^{j}\binom{K}{i}(N-1)^i.
\end{equation}

Fix a finite field $\mathbb{F}_q$ of characteristic two, where
\begin{equation}\label{eq:26}
q\geq N(N-1)^{j-1},
\end{equation}
independently of the file size $F$, since
\[
\max_{K-j+1\leq |S|\leq K}Na_{|S|} =N(N-1)^{j-1}.
\]

For now, suppose that $F$ is a multiple of $w_j\log_2 q$. Writing $L=F/(w_j\log_2q)$, each packet is a
vector in $\mathbb{F}_q^L$, and each packet-level matrix acts coordinatewise. The operation $\oplus$ is
addition in characteristic two. The field-size condition ensures that $\mathbb{F}_q$ contains enough
distinct elements to construct every Vandermonde matrix used in the delivery phase. For each user
$k\in[K]$, the pre-transformation cache vector is
\begin{equation}\label{eq:27}
\widetilde{Z}_k= \col\left( w_{n,S}^{(l)}: n\in[N],\,S\subseteq[K],\,k\in S,\, l\in[a_{|S|}] \right).
\end{equation}

Let $m_j$ denote the number of entries in $\widetilde{Z}_k$. The server independently and uniformly draws
\begin{equation}\label{eq:28}
T_k\sim\Unif(\GL(m_j,q)), \quad k\in[K],
\end{equation}
independently of the library and demands, where $\GL(m_j,q)$ denotes the set of all invertible $m_j\times
m_j$ matrices over $\mathbb{F}_q$.

The server applies the uniformly random invertible matrix $T_k$ to $\widetilde{Z}_k$, yielding the actual
cache content
\begin{equation}\label{eq:29}
Z_k=T_k\widetilde{Z}_k.
\end{equation}

Thus, $Z_k$ has the same number of packets as $\widetilde{Z}_k$. For user $k$, only packets whose labels
contain $k$ are included in $\widetilde{Z}_k$. Since every cached label $S$ must contain user $k$, the
remaining $|S|-1$ users can be selected from $[K]\setminus\{k\}$, yielding $\binom{K-1}{|S|-1}$ possible
labels. Each label indexes $a_{|S|}$ packets from each of the $N$ files. The number of packets $m_j$ in
$\widetilde{Z}_k$ is therefore
\begin{equation}\label{eq:30}
m_j =N\sum_{|S|=\max\{1,K-j\}}^{K} \binom{K-1}{|S|-1}a_{|S|} =N\sum_{i=0}^{\min\{j,K-1\}} \binom{K-1}{i}(N-1)^i =N\sum_{i=0}^{j}\binom{K-1}{i}(N-1)^i,
\end{equation}
where $\binom{K-1}{K-1}=1$ and the convention $\binom{K-1}{i}=0$ for $i>K-1$ is used. Since all packets have the same size, each packet
contains
\begin{equation}\label{eq:31}
\frac{F}{w_j} =\frac{F}{\sum_{i=0}^{j}\binom{K}{i}(N-1)^i} \quad\text{bits}.
\end{equation}

Since the invertible transformation preserves the cache size, the normalized cache size is
\begin{equation}\label{eq:32}
M_j= \frac{N\sum_{i=0}^{j}\binom{K-1}{i}(N-1)^i} {\sum_{i=0}^{j}\binom{K}{i}(N-1)^i}, \quad j\in[K].
\end{equation}

\subsection{Delivery Phase}

The server broadcasts the complete transmission $X^d$, including multicast packets $X_{S,\ell}$ and
public decoding matrices $J_k^d$, where $d=(d_1,\ldots,d_K)$, as follows. All packet and matrix positions
are ordered by fixed public conventions, independently of $d$.
\begin{equation}\label{eq:33}
X^d= \left( \left(X_{S,\ell}\right)_{ \substack{\emptyset\ne S\subseteq[K],\,a_{|S|-1}>0\\
  \ell\in[a_{|S|-1}]}}, (J_k^d)_{k\in[K]} \right).
\end{equation}

The multicast packets and decoding matrices are
\begin{equation}\label{eq:34}
X_{S,\ell} =N_{S,\ell}\oplus \bigoplus_{k\in S}w_{d_k,S\setminus\{k\}}^{(\ell)},
\end{equation}
\begin{equation}\label{eq:35}
J_k^d=\Gamma_k(d)T_k^{-1}.
\end{equation}

Here, the perturbation packets $N_{S,\ell}$ are generated by
\begin{equation}\label{eq:36}
\col(N_{S,\ell}:\ell\in[a_{|S|-1}]) = H_{|S|-1} \col\left( w_{n,S}^{(l)}:n\in[N],\,l\in[a_{|S|}] \right),
\end{equation}
for each nonempty subset $S\subseteq[K]$ satisfying $a_{|S|-1}>0$, where
\begin{equation}\label{eq:37}
H_{s-1}= \big[\alpha_c^{\,r}\big]_{\substack{0\le r<a_{s-1}\\1\le c\le Na_s}} \in\mathbb{F}_q^{a_{s-1}\times Na_s},\qquad s=|S|,
\end{equation}
with $\alpha_c^0=1$ also for $\alpha_c=0$. The points $\alpha_1,\ldots,\alpha_{Na_s}\in\mathbb{F}_q$ are
distinct, publicly known evaluation points. For every eligible subset $S$, $a_{|S|-1}=(N-1)a_{|S|}$, so
the input and output of~\eqref{eq:36} have $Na_{|S|}$ and $a_{|S|-1}$ packet coordinates, respectively.
Each square submatrix formed by retaining $a_{|S|-1}$ columns is a Vandermonde matrix with distinct
evaluation points and is invertible. In particular, deleting the $a_{|S|}$ columns of any one file gives
such a submatrix. When $a_{|S|-1}=1$, the matrix consists only of its all-ones row. For each user $k$,
the server selects $\Gamma_k(d)\in \GL(m_j,q)$ by the decoding construction below. The selection depends
on $d$ and the public packet order and field parameters, independently of the realized library and the
matrices $T_1,\ldots,T_K$.

For each multicast subset $S$ satisfying $K-j+1\leq|S|\leq K$, the server broadcasts
$a_{|S|-1}=(N-1)^{K-|S|+1}$ packets. There are $\binom{K}{|S|}$ subsets of cardinality $|S|$. Thus, the
total number of multicast packets $r_j$ is
\begin{equation}\label{eq:38}
r_j =\sum_{|S|=K-j+1}^{K}\binom{K}{|S|}a_{|S|-1} =\sum_{|S|=K-j+1}^{K} \binom{K}{|S|}(N-1)^{K-|S|+1} =(N-1)\sum_{i=0}^{j-1}\binom{K}{i}(N-1)^i.
\end{equation}

Moreover, the $K$ public decoding matrices $J_k^d$, each of dimension $m_j\times m_j$, require at most
$Km_j^2\log_2q$ additional bits. Hence, the normalized transmission rate satisfies
\begin{equation}\label{eq:39}
R_F\leq \frac{(N-1)\sum_{i=0}^{j-1}\binom{K}{i}(N-1)^i} {\sum_{i=0}^{j}\binom{K}{i}(N-1)^i} +\frac{Km_j^2\log_2q}{F}.
\end{equation}

For fixed $N,K,j$, the matrix overhead divided by $F$ tends to zero as $F\to\infty$. In the scaling with
fixed $N,j$ and varying $K$, the same condition is
\begin{equation}\label{eq:40}
F\gg Km_j^2\log_2q =\Theta(K^{2j+1}\log_2q).
\end{equation}

Therefore, letting $F\to\infty$ subject to~\eqref{eq:40} yields the achievable rate
\begin{equation}\label{eq:41}
R_j= \frac{(N-1)\sum_{i=0}^{j-1}\binom{K}{i}(N-1)^i} {\sum_{i=0}^{j}\binom{K}{i}(N-1)^i}, \quad j\in[K].
\end{equation}

\subsection{Interference Elimination and Rank Feasibility}

For each eligible subset $S$, user $k\in S$, and $\ell\in[a_{|S|-1}]$, decompose~\eqref{eq:34} as
\[
X_{S,\ell}=w_{d_k,S\setminus\{k\}}^{(\ell)}\oplus Y_{k,S,\ell}.
\]

The complete interference packet $Y_{k,S,\ell}$ consists of the perturbation and all requested terms
except the one intended for user $k$. The user can cancel this sum without identifying its
individual terms or learning the other users' demands.

Example~\ref{example:1} illustrates why the perturbations are needed. Consider $d=(1,1,1)$. Without
the perturbations, both interference packets for user $1$ are linear combinations of cached
requested packets with labels $\{1,2\}$ and $\{1,3\}$. The seven rows then have rank five. With the
perturbations, the two interference rows form an invertible $2\times 2$ submatrix when restricted to
the two non-requested file coordinates labeled $[3]$. The rank increases to seven, and the eight
remaining coordinate rows complete the cache basis.

In general, the perturbation for group $S$ draws on the layer with label size $|S|$, while the delivered
requested packets have labels of size $|S|-1$. The public Vandermonde matrix in~\eqref{eq:37} is
deterministic. Deleting the column block of file $d_k$ leaves $(N-1)a_{|S|}=a_{|S|-1}$ columns, giving a
square invertible submatrix. Appendix~A applies this argument to a group of maximum cardinality among those with nonzero
coefficients. This proves that the prescribed rows are linearly independent and that the specified
coordinate rows complete the basis.

The change of basis $\Gamma_k(d)$ specifies these outputs relative to the untransformed cache
$\widetilde{Z}_k$. The user instead holds $Z_k=T_k\widetilde{Z}_k$, so the public matrix
$J_k^d=\Gamma_k(d)T_k^{-1}$ implements the decoding basis through $J_k^dZ_k=\Gamma_k(d)\widetilde{Z}_k$.
The output contains the desired cached packets and the complete interference required for cancellation.
For each fixed demand vector, the independent secret transformation matrices $T_1,\ldots,T_K$ make
the public decoding matrices jointly uniform. The privacy
proof also uses Appendix~B to show that the cache and all multicast packets are jointly uniform even
after conditioning on those public matrices.

\par\addvspace{.45\baselineskip}\noindent\refstepcounter{remark}\label{remark:\arabic{remark}}\textit{Remark~\theremark\ (Relation to interference alignment).} Linear interference alignment~\cite{maleki} aims to reduce the dimension of the interference
subspace while preserving the decodability of the desired signals. In our scheme, user $k$ directly
obtains the complete interference packets $Y_{k,S,\ell}$ through $J_k^dZ_k$ and cancels them from
the corresponding multicast packets $X_{S,\ell}$. The MDS-coded perturbations ensure the linear
independence of the coefficient rows associated with $U_{k,d_k}$ and $Y_{k,S,\ell}$, enabling their
joint recovery without requiring a reduction in the dimension of the interference subspace.

\subsection{Proof of Correctness}

For demand vector $d$, user $k\in[K]$ multiplies its cache $Z_k$ by the public decoding matrix
$J_k^d$ included in $X^d$ to obtain
\begin{equation}\label{eq:42}
J_k^dZ_k =\Gamma_k(d)\widetilde{Z}_k = \begin{bmatrix} U_{k,d_k}\\
  \col\left( Y_{k,S,\ell}: \substack{k\in S\subseteq[K],\,a_{|S|-1}>0\\
  \ell\in[a_{|S|-1}]} \right)\\
  V_k \end{bmatrix}.
\end{equation}

The output positions of $U_{k,d_k}$ and the interference block follow the public order on eligible labels
and packet indices. These positions depend on $k$ and the construction parameters, so user $k$ can
identify the two blocks using its own demand and the broadcast. The existence of the invertible matrix
$\Gamma_k(d)$ yielding linearly independent coefficient rows on the right-hand side of~\eqref{eq:42} is
proved in Appendix~A. Here, $U_{k,d_k}$ contains all cached packets of file $W_{d_k}$, and $Y_{k,S,\ell}$
contains all terms of $X_{S,\ell}$ except the packet required by user $k$, as follows:
\begin{equation}\label{eq:43}
U_{k,d_k} =\col\left( w_{d_k,S}^{(l)}: S\subseteq[K],\,k\in S,\, l\in[a_{|S|}] \right),
\end{equation}
\begin{equation}\label{eq:44}
Y_{k,S,\ell} =N_{S,\ell}\oplus \bigoplus_{k'\in S\setminus\{k\}} w_{d_{k'},S\setminus\{k'\}}^{(\ell)}.
\end{equation}

The remaining vector $V_k$ consists of all cached packets in $\widetilde{Z}_k$ of non-requested files
$W_n$, $n\in[N]\setminus\{d_k\}$, whose labels $S$ satisfy $|S|=K-j$. These packets are used to complete
the cache-space basis. To see the block dimensions, let $u_j=m_j/N$ be the number of cached packets of
each file. For each retained label $A$ with $k\notin A$, the subset $S=A\cup\{k\}$ is eligible and
provides $a_{|A|}$ interference rows. Thus the first two blocks in~\eqref{eq:42} have $u_j$ and $w_j-u_j$
rows. The non-requested packet columns of eligible labels containing $k$ also number $w_j-u_j$: for each
such $S$, there are $(N-1)a_{|S|}=a_{|S|-1}$ columns. All remaining non-requested cache columns have
label size $K-j$. There are $m_j-w_j$ such columns, which are exactly the coordinates selected for $V_k$.
This block is empty when $j=K$.

User $k$ then cancels the interference in each eligible transmission containing $k$ to obtain the
corresponding missing requested packet:
\begin{equation}\label{eq:45}
X_{S,\ell}\oplus Y_{k,S,\ell} =w_{d_k,S\setminus\{k\}}^{(\ell)}.
\end{equation}

The bijection $A\mapsto A\cup\{k\}$ covers every missing label. This includes the empty label when $j=K$,
through the singleton multicast subset $\{k\}$. Thus the recovered packets and $U_{k,d_k}$ cover the
entire requested file, using only $(Z_k,X^d,d_k)$. With $X_D=X^D$ denoting the broadcast under the random
demand, correctness is
\begin{equation}\label{eq:46}
H(W_{D_k}\mid Z_k,X_D,D_k)=0,\quad k\in[K].
\end{equation}

\subsection{Proof of Demand Privacy}

For $k\in[K]$ and every demand realization $d=(d_1,\ldots,d_K)$, since $\Gamma_1(d),\ldots,\Gamma_K(d)$
are fixed invertible matrices and $T_1,\ldots,T_K$ are mutually independent and uniformly distributed on
$\GL(m_j,q)$, the matrices
\begin{equation}\label{eq:47}
J_k^d=\Gamma_k(d)T_k^{-1},\quad k\in[K],
\end{equation}
are also mutually independent and uniformly distributed over $\GL(m_j,q)$. Consequently, the conditional
distribution of $J_D=(J_1^D,\ldots,J_K^D)$ given $D=d$ is the same for every $d$. As proved in
Appendix~B, the coefficient rows associated with $\widetilde{Z}_k$ and all multicast packets are
jointly linearly independent.
Hence, the corresponding coefficient matrix has full row rank $m_j+r_j$. From~\eqref{eq:30},~\eqref{eq:32},
and~\eqref{eq:38}, the cache $Z_k$ and the multicast packets $X_{S,\ell}$ contain, respectively,
\begin{equation}\label{eq:48}
m_j\frac{F}{w_j} \quad\text{and}\quad r_j\frac{F}{w_j}\quad\text{bits.}
\end{equation}

Fix $D=d$ and $J_D=b$, where $b=(b_1,\ldots,b_K)\in\GL(m_j,q)^K$. For fixed $d$, the public decoding
matrices $J_k^d$ depend only on the secret transformation matrices $T_k$ and the fixed matrices
$\Gamma_k(d)$, and are therefore independent of the library. Hence, the library remains uniformly
distributed under this conditioning. Moreover,
\[
Z_k=b_k^{-1}\Gamma_k(d)\widetilde{Z}_k.
\]

\begin{samepage}Since $b_k^{-1}\Gamma_k(d)$ is invertible, the joint full-row-rank property established in Appendix~B is
preserved. Thus, conditional on $D=d$ and $J_D=b$, the cache and all multicast packets are jointly
uniform on $\mathbb{F}_q^{(m_j+r_j)L}$. Each output of the coordinatewise linear map has
$q^{(Nw_j-m_j-r_j)L}$ library preimages. Thus each valid cache and multicast tuple has probability
$q^{-(m_j+r_j)L}=2^{-(m_j+r_j)F/w_j}$. Combining this with
\[
\Pr(J_D=b\mid D=d)=|\GL(m_j,q)|^{-K},
\]
we obtain
\begin{equation}\label{eq:49}
\Pr\left( J_D=b,\, Z_k=z,\, (X_{S,\ell})_{S,\ell}=x \mid D=d \right)  = |\GL(m_j,q)|^{-K} 2^{-(m_j+r_j)F/w_j}.
\end{equation}

\end{samepage}The formula holds for each $b\in\GL(m_j,q)^K$ and each cache and multicast tuple of the prescribed
dimensions. These dimensions and the support are independent of $d$; values outside the support have
probability zero for every $d$. The tuple in~\eqref{eq:49} comprises the cache and the whole broadcast,
including every public decoding matrix. Any decoded basis component, including $V_k$, is a deterministic
function of this observation. Hence the required conditional mutual information is
\begin{equation}\label{eq:50}
I(D_{[K]\setminus\{k\}};Z_k,X_D\mid D_k)=0.
\end{equation}

For sufficiently large arbitrary $F$, set $B=w_j\log_2 q$ and apply the construction to the first $F'=B\lfloor F/B\rfloor$ bits of each file. Broadcast the remaining bits of \emph{all} files in a fixed order and cache none of them. These bits are independent of the demands and of the observation generated from the prefixes. Thus correctness and privacy are preserved, the cache uses at most $M_j F$ bits, and the additional transmission costs fewer than $NB$ bits for fixed $N,K,j$.

Finally, $(N,0)$ is achieved by caching the entire library at every user. Memory sharing among this point
and the $K$ layered schemes splits every file into independent portions and applies each scheme with
independent server randomness. Conditional on the full demand vector, the observations for the portions
have a product law, and each factor is independent of the other users' demands conditional on the user's
demand. For a target convex combination, round the lengths of all portions except one with minimum cache
size down to integers and assign the remaining bits to that portion. The resulting cache budget does
not exceed the target budget, and the rounding changes the normalized rate by a vanishing amount.
Memory and rate are the corresponding weighted sums in the large-file limit. This achieves the
lower convex envelope in Theorem~\ref{theorem:1}.

%% file: sections/converse.tex
\section{Proof of Converse Bound}\label{sec:converse}

We first establish symmetry and correctness identities for joint entropies, then apply them to the
special case $N=K=3$ and to general $N,K\geq3$.

\subsection{Symmetry and Entropy Equalities}

\statement{Proposition}{proposition} For any demand-private coded caching scheme, a user-index-symmetric
and file-index-symmetric scheme can be constructed without increasing the normalized cache size or
delivery rate. Consequently, in proving Theorem~\ref{theorem:2}, we may assume that joint entropies are invariant under
simultaneous relabeling of the file and user indices and the corresponding demand indices.

\noindent\textit{Proof.} Use the symmetrization in~\cite[Proposition~1]{tian}. For an original code on
$F_0$-bit files, split each new file into $N!K!$ independent $F_0$-bit subfiles indexed by file and user
permutations. On each indexed sublibrary run an independently randomized copy of the original code with
the corresponding relabeling, using the same copy of the library and randomness for all fixed-demand
transmissions of that component. Concatenate its contributions to each cache and broadcast in a fixed
order.

Correctness holds blockwise. Conditional on the full demand vector, each user's cache and broadcast
observations from the components are independent, since the sublibraries and the private randomness are
independent across components and jointly independent of the demands. For each component its observation
law depends on the demand only through the relabeled user's own demand, by~\eqref{eq:3b}. Their product
is therefore private. The file size, storage budget and broadcast budget all scale by $N!K!$. Finally,
applying any common file and user relabeling permutes the component indices by composition of
permutations. Together with the corresponding fixed reordering of subfiles and component outputs, this
preserves the joint laws up to coordinate permutations. In particular, it preserves joint entropies
involving any finite collection of fixed-demand transmissions.\nobreak\hfill\mbox{\enspace\(\square\)}

By user-index symmetry, for any $k,k'\in[K]$, we have~\eqref{eq:51}. If users $k$ and $k^\prime$ request
the same file in each of a finite collection of demands $d,d^\prime,\ldots$, exchanging them fixes every
demand in the collection. The same symmetry then gives~\eqref{eq:52}.
\begin{equation}\label{eq:51}
H(Z_k)=H(Z_{k'}),
\end{equation}
\begin{equation}\label{eq:52}
H(Z_k,X_d,X_{d'},\ldots) =H(Z_{k'},X_d,X_{d'},\ldots).
\end{equation}

For file subsets $S,S'\subseteq[N]$ with $|S|=|S'|$ and any $i,i',k,k'\in[K]$, file-index and user-index
symmetry give
\begin{equation}\label{eq:53}
H(W_S,Z_k)=H(W_{S'},Z_{k'}),
\end{equation}
\begin{equation}\label{eq:54}
H(W_S,Z_k,Z_{k'})=H(W_{S'},Z_k,Z_{k'}),\quad k\ne k',
\end{equation}
\begin{equation}\label{eq:55}
H(W_S,Z_k,Z_{k'})=H(W_{S'},Z_i,Z_{i'}), \quad k\ne k',\ i\ne i'.
\end{equation}

\statement{Lemma}{lemma} Consider any demand-private coded caching scheme satisfying the correctness and
demand-privacy constraints. For any user $k\in[K]$ and demand vectors $d,d'\in[N]^K$ satisfying
$d_k=d'_k$, we have
\[
(W_{d_k},Z_k,X_d)\overset{\mathrm d}{=}(W_{d_k},Z_k,X_{d'}).
\]

\noindent\textit{Proof.} Put $i=d_k=d'_k$. Since all demand vectors have positive probability and
$(W_{[N]},P)$ is independent of $D$,~\eqref{eq:3b} implies that $(Z_k,X_d)$ and $(Z_k,X_{d'})$ have the
same law: each is the law of $(Z_k,X_D)$ conditioned on the corresponding full demand, and this law
depends only on $D_k=i$. By~\eqref{eq:3a}, a single decoder using the user's own demand $i$ recovers $W_i$ almost
surely from either observation. Applying the same map that appends the decoder output to both
observations proves the claimed equality in distribution, as
in~\cite[Lemma~4]{gurjarpadhye}.\nobreak\hfill\mbox{\enspace\(\square\)}

\statement{Corollary}{corollary} For a user-index-symmetric and file-index-symmetric demand-private
scheme, for any $k,k'\in[K]$ and demand vectors $d,d'\in[N]^K$, the following equalities hold:
\begin{equation}\label{eq:56}
H(X_d)=H(X_{d'}),
\end{equation}
\begin{equation}\label{eq:57}
H(Z_k,X_d)=H(Z_{k'},X_{d'}),
\end{equation}
\begin{equation}\label{eq:58}
H(W_{d_k},X_d)=H(W_{d'_{k'}},X_{d'}).
\end{equation}

Moreover, correctness implies
\begin{equation}\label{eq:59}
H(W_{d_k},Z_k,X_d)=H(Z_k,X_d).
\end{equation}

For any fixed $k\in[K]$, positive integer $m$, and demand vectors $d^{(1)},\ldots,d^{(m)}\in[N]^K$, we
have
\begin{equation}\label{eq:60}
H\big((W_{d_k^{(t)}})_{t=1}^m,Z_k,(X_{d^{(t)}})_{t=1}^m\big)   =H\big(Z_k,(X_{d^{(t)}})_{t=1}^m\big).
\end{equation}

The demand vectors and requested files may repeat.

\noindent\textit{Proof.} Choose a demand vector $\widetilde{d}$ obtained from $d$ by a user permutation
taking $k$ to $k^\prime$ and a file permutation taking $d_k$ to $d^\prime_{k^\prime}$, so that
$\widetilde{d}_{k'}=d'_{k'}$. Symmetry gives the corresponding entropy equalities with $\widetilde{d}$.
Since $\widetilde{d}_{k'}=d'_{k'}$, the preceding lemma gives
$(W_{d'_{k'}},Z_{k'},X_{\widetilde{d}})\overset{\mathrm d}{=}(W_{d'_{k'}},Z_{k'},X_{d'})$. Taking
marginals proves~\eqref{eq:56}--\eqref{eq:58}. The correctness constraint gives~\eqref{eq:59}. Let
$B=(X_{d^{(t)}})_{t=1}^m$. For each $t\in[m]$, single-transmission correctness and conditioning on the
full tuple give
\[
0\le H(W_{d_k^{(t)}}\mid Z_k,B) \le H(W_{d_k^{(t)}}\mid Z_k,X_{d^{(t)}})=0.
\]

By the conditional entropy chain rule,
\[
\begin{aligned}
  0 &\le H\big((W_{d_k^{(t)}})_{t=1}^m\mid Z_k,B\big)\\
  &=\sum_{t=1}^m H\big(W_{d_k^{(t)}}\mid Z_k,B,(W_{d_k^{(u)}})_{u=1}^{t-1}\big)\\
  &\le\sum_{t=1}^m H(W_{d_k^{(t)}}\mid Z_k,B)=0,
\end{aligned}
\]
which gives~\eqref{eq:60}. This argument allows repeated demands and files and uses no independence
assumption on the transmissions.\nobreak\hfill\mbox{\enspace\(\square\)}

The following derivations use submodularity and monotonicity of joint entropy and independence of the
files.

\subsection{\texorpdfstring{The Case $N=K=3$}{The Case N=K=3}}

\statement{Example}{example} By Proposition~\ref{proposition:1}, we may assume user-index and file-index symmetry. All
fixed-demand transmissions below use the same library and server randomness $(W_{[3]},P)$. Consider the
demand vectors $(1,1,1)$, $(1,2,1)$, and $(1,3,1)$, and define
\[
B=(X_{(1,1,1)},X_{(1,2,1)},X_{(1,3,1)}).
\]

Users 1 and 3 request $W_1$ in every demand vector associated with $B$, while user 2 requests each of the
three files. Since $d_1=1$ in all three cases, demand privacy gives the same law for $(Z_1,X_d)$ by
Lemma~\ref{lemma:1}. Thus the three joint entropies coincide, as in Corollary~\ref{corollary:1},~\eqref{eq:57}. By~\eqref{eq:59}, we
may adjoin $W_1$ to each observation. Applying submodularity twice with common variables $(W_1,Z_1)$ and
then using~\eqref{eq:60} gives
\begin{equation}\label{eq:61}
\begin{aligned}
  3H(Z_1,X_{(1,1,1)}) &= \sum_{d\in\{(1,1,1),(1,2,1),(1,3,1)\}}H(Z_1,X_d)\\
  &=\sum_{d\in\{(1,1,1),(1,2,1),(1,3,1)\}} H(W_1,Z_1,X_d)\\
  &\ge H(W_1,Z_1,X_{(1,1,1)},X_{(1,2,1)})+H(W_1,Z_1)+H(W_1,Z_1,X_{(1,3,1)})\\
  &\ge H(W_1,Z_1,B)+2H(W_1,Z_1)\\
  &=H(Z_1,B)+2H(W_1,Z_1).
\end{aligned}
\end{equation}

Under $(1,1,1)$, users 1 and 2 have equal observation entropies by~\eqref{eq:57}, and user 2 decodes
$W_1$. Apply submodularity with common variables $(W_1,X_{(1,1,1)})$. Since user 2 requests $W_1,W_2,W_3$
in turn, $(Z_2,B)$ recovers all three files by~\eqref{eq:60}. Monotonicity and file independence then
give
\begin{equation}\label{eq:62}
\begin{aligned}
  H(Z_1,X_{(1,1,1)})+H(W_1,B) &=H(Z_2,X_{(1,1,1)})+H(W_1,B)\\
  &=H(W_1,Z_2,X_{(1,1,1)})+H(W_1,B)\\
  &\ge H(W_1,Z_2,B)+H(W_1,X_{(1,1,1)})\\
  &=H(W_1,W_2,W_3,Z_2,B)+H(W_1,X_{(1,1,1)})\\
  &\ge 3F+H(W_1,X_{(1,1,1)}).
\end{aligned}
\end{equation}

Swapping users 1 and 3 leaves every demand in $B$ unchanged, so~\eqref{eq:52} applies to the entire
tuple. Both users decode $W_1$. Apply submodularity with common variables $(W_1,B)$ and then drop $B$
from the first joint entropy by monotonicity:
\begin{equation}\label{eq:63}
\begin{aligned}
  2H(Z_1,B) &=H(Z_1,B)+H(Z_3,B)\\
  &=H(W_1,Z_1,B)+H(W_1,Z_3,B)\\
  &\ge H(W_1,Z_1,Z_3,B)+H(W_1,B)\\
  &\ge H(W_1,Z_1,Z_3)+H(W_1,B).
\end{aligned}
\end{equation}

Combining twice~\eqref{eq:61} with~\eqref{eq:62} and~\eqref{eq:63}, and cancelling $H(W_1,B)$, gives
\begin{equation}\label{eq:64}
7H(Z_1,X_{(1,1,1)}) \ge H(W_1,Z_1,Z_3)+3F+H(W_1,X_{(1,1,1)}) +4H(W_1,Z_1).
\end{equation}

Use~\eqref{eq:55} and~\eqref{eq:57} on the two entropies separately. Under $(1,2,1)$, user 2 decodes
$W_2$. After submodularity on $(W_2,Z_2)$, user 1 can use the cache and transmission in the joint term to
recover $W_1$. We then drop the transmission by monotonicity and apply~\eqref{eq:53} and~\eqref{eq:54}:
\begin{equation}\label{eq:65}
\begin{aligned}
  H(W_1,Z_1,Z_3)+H(Z_1,X_{(1,1,1)}) &=H(W_2,Z_1,Z_2)+H(Z_2,X_{(1,2,1)})\\
  &=H(W_2,Z_1,Z_2)+H(W_2,Z_2,X_{(1,2,1)})\\
  &\ge H(W_2,Z_1,Z_2,X_{(1,2,1)})+H(W_2,Z_2)\\
  &=H(W_1,W_2,Z_1,Z_2,X_{(1,2,1)})+H(W_2,Z_2)\\
  &\ge H(W_1,W_2,Z_1,Z_2)+H(W_2,Z_2)\\
  &=H(W_2,W_3,Z_1,Z_2)+H(W_1,Z_1).
\end{aligned}
\end{equation}

Adding this to~\eqref{eq:64} and cancelling the common term gives
\begin{equation}\label{eq:66}
8H(Z_1,X_{(1,1,1)}) \ge H(W_2,W_3,Z_1,Z_2)+3F+H(W_1,X_{(1,1,1)}) +5H(W_1,Z_1).
\end{equation}

For the first term below, use~\eqref{eq:53}. For the second,~\eqref{eq:58} compares user 1 under
$(1,1,1)$ with user 3 under $(1,2,3)$. This equality concerns only the requested file and the
transmission. We apply submodularity to the resulting two entropies with common variable $W_3$, whose
entropy is $F$:
\begin{equation}\label{eq:67}
\begin{aligned}
  H(W_1,Z_1)+H(W_1,X_{(1,1,1)}) &=H(W_3,Z_2)+H(W_3,X_{(1,2,3)})\\
  &\ge H(W_3,Z_2,X_{(1,2,3)})+F.
\end{aligned}
\end{equation}

Apply~\eqref{eq:67} to the last two terms below. Under $(1,2,3)$, user 2 recovers $W_2$ from
$(Z_2,X_{(1,2,3)})$. After adjoining $W_2$, apply submodularity with common variables $(W_2,W_3,Z_2)$.
The union contains $(Z_1,X_{(1,2,3)})$, so we may adjoin $W_1$ by correctness. Dropping the caches and
broadcast from the union and using file independence yields
\begin{equation}\label{eq:68}
\begin{aligned}
  &H(W_2,W_3,Z_1,Z_2)+H(W_1,Z_1)+H(W_1,X_{(1,1,1)})\\
  &\ge H(W_2,W_3,Z_1,Z_2)+H(W_3,Z_2,X_{(1,2,3)})+F\\
  &=H(W_2,W_3,Z_1,Z_2)+H(W_2,W_3,Z_2,X_{(1,2,3)})+F\\
  &\ge H(W_2,W_3,Z_1,Z_2,X_{(1,2,3)})+H(W_2,W_3,Z_2)+F\\
  &=H(W_1,W_2,W_3,Z_1,Z_2,X_{(1,2,3)})+H(W_2,W_3,Z_2)+F\\
  &\ge H(W_1,W_2,W_3)+H(W_2,W_3,Z_2)+F\\
  &=4F+H(W_2,W_3,Z_2).
\end{aligned}
\end{equation}

Substitution into~\eqref{eq:66} yields
\begin{equation}\label{eq:69}
8H(Z_1,X_{(1,1,1)}) \ge 7F+H(W_2,W_3,Z_2)+4H(W_1,Z_1).
\end{equation}

By~\eqref{eq:53}, the entropy of any two distinct files together with $Z_2$ is the same for all file
pairs. The common variables in the two applications of submodularity below are $(W_1,Z_2)$ and $Z_2$,
respectively.
\begin{equation}\label{eq:70}
\begin{aligned}
  2H(W_2,W_3,Z_2) &=H(W_1,W_2,Z_2)+H(W_1,W_3,Z_2)\\
  &\ge H(W_1,W_2,W_3,Z_2)+H(W_1,Z_2),
\end{aligned}
\end{equation}
\begin{equation}\label{eq:71}
H(W_2,W_3,Z_2)+H(W_1,Z_2) \ge H(W_1,W_2,W_3,Z_2)+H(Z_2).
\end{equation}

Add the two inequalities and cancel $H(W_1,Z_2)$. Monotonicity allows us to drop $Z_2$ from the joint
entropy of all files and the cache. File independence gives $H(W_1,W_2,W_3)=3F$. Thus,
\begin{equation}\label{eq:72}
\begin{aligned}
  3H(W_2,W_3,Z_2) &\ge 2H(W_1,W_2,W_3,Z_2)+H(Z_2)\\
  &\ge 2H(W_1,W_2,W_3)+H(Z_2)=6F+H(Z_2).
\end{aligned}
\end{equation}

For user 1, use file-index symmetry, apply submodularity twice with common variable $Z_1$, and then use
monotonicity and file independence in the last line:
\begin{equation}\label{eq:73}
\begin{aligned}
  3H(W_1,Z_1) &=H(W_1,Z_1)+H(W_2,Z_1)+H(W_3,Z_1)\\
  &\ge H(W_1,W_2,Z_1)+H(Z_1)+H(W_3,Z_1)\\
  &\ge H(W_1,W_2,W_3,Z_1)+2H(Z_1)\\
  &\ge H(W_1,W_2,W_3)+2H(Z_1)=3F+2H(Z_1).
\end{aligned}
\end{equation}

Substituting~\eqref{eq:72} and~\eqref{eq:73} into~\eqref{eq:69}, and using user symmetry~\eqref{eq:51},
gives
\begin{equation}\label{eq:74}
\begin{aligned}
  8H(Z_1,X_{(1,1,1)}) &\ge 13F+\tfrac{1}{3}H(Z_2)+\tfrac{8}{3}H(Z_1)\\
  &=13F+3H(Z_1).
\end{aligned}
\end{equation}

Finally, subadditivity and~\eqref{eq:74} give
\begin{equation}\label{eq:75}
8H(Z_1)+8H(X_{(1,1,1)}) \ge 8H(Z_1,X_{(1,1,1)}) \ge13F+3H(Z_1).
\end{equation}

Subtracting $3H(Z_1)$ and using $H(Z_1)\le MF$ and $H(X_{(1,1,1)})\le R_F F$ gives $5M+8R_F\ge13$ after
division by $F$. Since $\limsup_{F\to\infty}R_F\le R$, we obtain $5M+8R\ge13$.

\subsection{\texorpdfstring{Converse for Arbitrary $N,K\geq3$}{Converse for Arbitrary N, K >= 3}}

For $k\in\{2,\ldots,K-1\}$ and $n\in\{2,\ldots,N\}$, define
\[
d_{k,n}=(\underbrace{1,\ldots,1}_{k-1},n, \underbrace{1,\ldots,1}_{K-k}).
\]

For $1\le k\le K-1$, let
\[
B_k=(X_{(1,\ldots,1)},(X_{d_{k',n}})_{2\le k'\le k,\ 2\le n\le N}), \qquad B_1=X_{(1,\ldots,1)}.
\]

Then $B_k$ contains $1+(k-1)(N-1)$ transmissions. Users $2,\ldots,K-1$ vary their requests,
while users $1$ and $K$ always request $W_1$. Keeping these two users fixed permits the terminal
symmetry step in~\eqref{eq:80}. Put
\[
\lambda=\frac{(N-1)(K-2)(K+1)}{2}.
\]

For each $k=1,\ldots,K-1$, put $L_k=1+(k-1)(N-1)$ and $U=(W_1,Z_1)$. By~\eqref{eq:57} and~\eqref{eq:59},
every transmission component $X_d$ of $B_k$ satisfies $H(Z_1,X_{(1,\ldots,1)})=H(U,X_d)$. Sum over the
$L_k$ components, counting tuple positions, and use $\sum_{X_d\text{ in }B_k}H(X_d\mid U)\ge H(B_k\mid
U)$. This bounds the sum below by $H(U,B_k)+(L_k-1)H(U)$. By~\eqref{eq:60}, $H(U,B_k)=H(Z_1,B_k)$ and
hence
\begin{equation}\label{eq:76}
[1+(k-1)(N-1)]H(Z_1,X_{(1,\ldots,1)}) \ge H(Z_1,B_k)+(k-1)(N-1)H(W_1,Z_1).
\end{equation}

Summing these inequalities, with the last one counted twice, yields
\begin{equation}\label{eq:77}
(K+\lambda)H(Z_1,X_{(1,\ldots,1)}) \ge\sum_{k=1}^{K-2}H(Z_1,B_k)+2H(Z_1,B_{K-1}) +\lambda H(W_1,Z_1).
\end{equation}

For $k=2,\ldots,K-1$, swapping users $1$ and $k$ leaves every demand in $B_{k-1}$ unchanged.
Thus~\eqref{eq:52} applies to the entire tuple. User $k$ recovers $W_1$ from $Z_k$ and $B_{k-1}$, and all
$N$ files from $Z_k$ and $B_k$. Submodularity with common variables $(W_1,B_{k-1})$ and correctness give
\begin{equation}\label{eq:78}
\begin{aligned}
  H(Z_1,B_{k-1})+H(W_1,B_k) &=H(Z_k,B_{k-1})+H(W_1,B_k)\\
  &=H(W_1,Z_k,B_{k-1})+H(W_1,B_k)\\
  &\ge H(W_1,Z_k,B_k)+H(W_1,B_{k-1})\\
  &=H(W_{[N]},Z_k,B_k)+H(W_1,B_{k-1})\\
  &\ge NF+H(W_1,B_{k-1}).
\end{aligned}
\end{equation}

Each varying user contributes the entropy of the entire library, while the difference between
consecutive entropies $H(W_1,B_k)$ telescopes. The terminal term is matched by the two fixed users
in~\eqref{eq:80}, explaining the double weight of the final term in~\eqref{eq:77}.
Summing~\eqref{eq:78} over $k=2,\ldots,K-1$ and cancelling the common terms gives
\begin{equation}\label{eq:79}
\sum_{k=1}^{K-2}H(Z_1,B_k)+H(W_1,B_{K-1}) \ge(K-2)NF+H(W_1,X_{(1,\ldots,1)}).
\end{equation}

Swapping users $1$ and $K$ fixes every demand in $B_{K-1}$. Both users recover $W_1$, so~\eqref{eq:52},
correctness, and submodularity give
\begin{equation}\label{eq:80}
\begin{aligned}
  2H(Z_1,B_{K-1}) &=H(Z_1,B_{K-1})+H(Z_K,B_{K-1})\\
  &\ge H(W_1,Z_1,Z_K,B_{K-1})+H(W_1,B_{K-1})\\
  &\ge H(W_1,Z_1,Z_K)+H(W_1,B_{K-1}).
\end{aligned}
\end{equation}

Combining~\eqref{eq:77}--\eqref{eq:80} and applying~\eqref{eq:55} to replace the pair $(Z_1,Z_K)$ by
$(Z_1,Z_2)$ in the joint entropy with $W_1$ gives
\begin{equation}\label{eq:81}
(K+\lambda)H(Z_1,X_{(1,\ldots,1)})  \ge H(W_1,Z_1,Z_2)+(K-2)NF +H(W_1,X_{(1,\ldots,1)})+\lambda H(W_1,Z_1).
\end{equation}

Next, let $d_{2,2}=(1,2,1,\ldots,1)$. In the following chain,~\eqref{eq:54} and~\eqref{eq:57} give the
first equality. User $2$ recovers $W_2$ and user $1$ recovers $W_1$ under $d_{2,2}$. Submodularity with
common variables $(W_2,Z_2)$ therefore gives the inequality after adjoining $W_1$ to the joint
observation. The final equality uses~\eqref{eq:53}.
\begin{equation}\label{eq:82}
\begin{aligned}
  &H(W_1,Z_1,Z_2)+H(Z_1,X_{(1,\ldots,1)})\\
  &=H(W_2,Z_1,Z_2)+H(Z_2,X_{d_{2,2}})\\
  &=H(W_2,Z_1,Z_2)+H(W_2,Z_2,X_{d_{2,2}})\\
  &\ge H(W_1,W_2,Z_1,Z_2)+H(W_2,Z_2)\\
  &=H(W_1,W_2,Z_1,Z_2)+H(W_1,Z_1).
\end{aligned}
\end{equation}

Let $W_{[s]}=(W_1,\ldots,W_s)$, with $W_{[0]}$ the empty tuple. For $1\le s\le N-1$, file-index symmetry
and entropy submodularity give
\begin{equation}\label{eq:83}
\begin{aligned}
  2H(W_{[s]},Z_1,Z_2) &=H(W_{[s]},Z_1,Z_2) +H(W_{[s-1]},W_{s+1},Z_1,Z_2)\\
  &\ge H(W_{[s+1]},Z_1,Z_2) +H(W_{[s-1]},Z_1,Z_2).
\end{aligned}
\end{equation}

Thus the successive differences are nonincreasing, and for $s=1,\ldots,N-2$,
\begin{equation}\label{eq:84}
H(W_{[s+1]},Z_1,Z_2)-H(W_{[s]},Z_1,Z_2) \le H(W_1,W_2,Z_1,Z_2)-H(W_1,Z_1,Z_2).
\end{equation}

Summing~\eqref{eq:84} over $s=1,\ldots,N-2$ and applying~\eqref{eq:82} yields
\[
\begin{aligned}
  &H(W_{[N-1]},Z_1,Z_2)-H(W_1,Z_1,Z_2)\\
  &\quad=\sum_{s=1}^{N-2} \big[H(W_{[s+1]},Z_1,Z_2)-H(W_{[s]},Z_1,Z_2)\big]\\
  &\quad\le (N-2)\big[H(W_1,W_2,Z_1,Z_2)-H(W_1,Z_1,Z_2)\big]\\
  &\quad\le (N-2)\big[H(Z_1,X_{(1,\ldots,1)})-H(W_1,Z_1)\big].
\end{aligned}
\]

Since $[N-1]$ and $[2:N]$ both have $N-1$ file indices,~\eqref{eq:54} gives
\begin{equation}\label{eq:85}
H(W_1,Z_1,Z_2)+(N-2)H(Z_1,X_{(1,\ldots,1)}) \ge H(W_{[2:N]},Z_1,Z_2)+(N-2)H(W_1,Z_1).
\end{equation}

Adding~\eqref{eq:85} to~\eqref{eq:81} yields
\begin{equation}\label{eq:86}
\begin{aligned}
  &(K+\lambda+N-2)H(Z_1,X_{(1,\ldots,1)})\\
  &\ge H(W_{[2:N]},Z_1,Z_2)+(K-2)NF +H(W_1,X_{(1,\ldots,1)})\\
  &\qquad+(\lambda+N-2)H(W_1,Z_1).
\end{aligned}
\end{equation}

Let $e$ be the demand in which users $2$ and $K$ request $W_2$ and $W_3$, respectively, and all other
users request $W_1$. This definition includes $e=(1,2,3)$ when $K=3$. Submodularity with common variable
$W_3$, together with $H(W_3)=F$, gives the first inequality below. The equality follows
from~\eqref{eq:53} and~\eqref{eq:58}, using user $K$ under $e$ and user $1$ under the all-one demand.
\begin{equation}\label{eq:87}
\begin{aligned}
  H(W_3,Z_2,X_e) &\le H(W_3,Z_2)+H(W_3,X_e)-F\\
  &=H(W_1,Z_1)+H(W_1,X_{(1,\ldots,1)})-F.
\end{aligned}
\end{equation}

For $4\le n\le N$, the entropy chain rule and conditioning give $H(W_n,Z_2,X_e)\le H(W_n,Z_2)+H(X_e)$.
File and user symmetry give $H(W_n,Z_2)=H(W_1,Z_1)$, and~\eqref{eq:56} equates the transmission
entropies. Thus,
\begin{equation}\label{eq:88}
H(W_n,Z_2,X_e) \le H(W_1,Z_1)+H(X_{(1,\ldots,1)}).
\end{equation}

Under demand $e$, user $2$ recovers $W_2$ from $(Z_2,X_e)$. Applying conditional subadditivity with
common variables $(Z_2,X_e)$, we obtain
\[
\begin{aligned}
  H(W_{[2:N]},Z_2,X_e)&=H(W_{[3:N]},Z_2,X_e)\\
  &\le \sum_{n=3}^{N}H(W_n,Z_2,X_e)-(N-3)H(Z_2,X_e).
\end{aligned}
\]

For $N=3$, the sum contains only the $n=3$ term. Using~\eqref{eq:87} for that term and~\eqref{eq:88} for
the other $N-3$ terms, then applying~\eqref{eq:57}, gives
\begin{equation}\label{eq:89}
\begin{aligned}
  &H(W_{[2:N]},Z_2,X_e)\\
  &\le (N-2)H(W_1,Z_1)+H(W_1,X_{(1,\ldots,1)})-F\\
  &\quad +(N-3)H(X_{(1,\ldots,1)}) -(N-3)H(Z_1,X_{(1,\ldots,1)}).
\end{aligned}
\end{equation}

On the other hand,
\begin{equation}\label{eq:90}
\begin{aligned}
  &H(W_{[2:N]},Z_1,Z_2)+H(W_{[2:N]},Z_2,X_e)\\
  &\ge H(W_{[2:N]},Z_1,Z_2,X_e)+H(W_{[2:N]},Z_2)\\
  &=H(W_{[N]},Z_1,Z_2,X_e)+H(W_{[2:N]},Z_2)\\
  &\ge NF+H(W_{[2:N]},Z_2).
\end{aligned}
\end{equation}

The equality in~\eqref{eq:90} uses recovery of $W_1$ from $(Z_1,X_e)$. The last inequality uses
monotonicity and the independence of the $N$ files, each with entropy $F$. Rearranging~\eqref{eq:89} puts
its $-F$ term on the left with $H(W_{[2:N]},Z_2,X_e)$. With~\eqref{eq:90}, this gives
\begin{equation}\label{eq:91}
\begin{aligned}
  &H(W_{[2:N]},Z_1,Z_2)+(N-2)H(W_1,Z_1)\\
  &\quad+H(W_1,X_{(1,\ldots,1)})+(N-3)H(X_{(1,\ldots,1)})\\
  &\quad-(N-3)H(Z_1,X_{(1,\ldots,1)})\\
  &\ge (N+1)F+H(W_{[2:N]},Z_2).
\end{aligned}
\end{equation}

Add $(N-3)[H(X_{(1,\ldots,1)})-H(Z_1,X_{(1,\ldots,1)})]$ to both sides of~\eqref{eq:86}.
Then~\eqref{eq:91} bounds the resulting terms on the right. The coefficients simplify to
$K+\lambda+N-2-(N-3)=K+\lambda+1$ on the left and $(K-2)N+(N+1)=(K-1)N+1$ for the file-size term on the
right. By~\eqref{eq:53}, $W_{[2:N]}$ can be replaced by $W_{[N-1]}$ in the joint entropy with $Z_2$. This
yields
\begin{equation}\label{eq:92}
(K+\lambda+1)H(Z_1,X_{(1,\ldots,1)}) +(N-3)H(X_{(1,\ldots,1)})  \ge [(K-1)N+1]F+H(W_{[N-1]},Z_2) +\lambda H(W_1,Z_1).
\end{equation}

Following the same argument as in~\eqref{eq:83}, file-index symmetry and submodularity give, for any
$k\in[K]$ and $1\le s\le N-1$,
\[
\begin{aligned}
  2H(W_{[s]},Z_k)&=H(W_{[s]},Z_k)+H(W_{[s-1]},W_{s+1},Z_k)\\
  &\ge H(W_{[s+1]},Z_k)+H(W_{[s-1]},Z_k).
\end{aligned}
\]
Thus, the successive differences of $H(W_{[s]},Z_k)$ are nonincreasing in $s$. Consequently,
\[
\frac{H(W_{[s]},Z_k)-H(Z_k)}{s}
\ge \frac{H(W_{[N]},Z_k)-H(Z_k)}{N}.
\]
Since $H(W_{[N]},Z_k)\ge H(W_{[N]})=NF$, we obtain
\begin{equation}\label{eq:93}
H(W_{[s]},Z_k)\ge sF+\frac{N-s}{N}H(Z_k).
\end{equation}

Because $\lambda\ge0$, we may apply~\eqref{eq:93} to the two joint entropies on the right
of~\eqref{eq:92} with their respective weights $1$ and $\lambda$. The file-size coefficient becomes
$[(K-1)N+1]+(N-1)+\lambda=KN+\lambda$. On the left, use $H(Z_1,X_{(1,\ldots,1)})\le
H(Z_1)+H(X_{(1,\ldots,1)})$. Finally,~\eqref{eq:51} gives $H(Z_2)=H(Z_1)$, so
\begin{equation}\label{eq:94}
(K+\lambda+1)H(Z_1)+(K+\lambda+N-2)H(X_{(1,\ldots,1)})  \ge (KN+\lambda)F+ \frac{1+(N-1)\lambda}{N}H(Z_1).
\end{equation}

Move the cache entropy term on the right to the left and multiply by $2N$. Substituting
$\lambda=(N-1)(K-2)(K+1)/2$ gives
\[
\begin{aligned}
  2N(K+\lambda+1)-2[1+(N-1)\lambda] &=K[2+(K+1)(N-1)],\\
  2N(K+\lambda+N-2) &=N(K-1)[2+K(N-1)],\\
  2N(KN+\lambda) &=N[2K+(K-1)(K+2)(N-1)].
\end{aligned}
\]

Consequently,
\begin{equation}\label{eq:95}
K[2+(K+1)(N-1)]H(Z_1)  +N(K-1)[2+K(N-1)]H(X_{(1,\ldots,1)})  \ge N[2K+(K-1)(K+2)(N-1)]F.
\end{equation}

The coefficients of both entropies in~\eqref{eq:95} are positive for $N,K\geq3$. Substitute $H(Z_1)\le
MF$ and $H(X_{(1,\ldots,1)})\le R_F F$, where $R_F$ is the normalized worst-case transmission rate for
files of $F$ bits. Dividing by $F$ gives~\eqref{eq:20} with $R_F$ in place of $R$. Along any achievable
sequence, $\limsup_{F\to\infty}R_F\le R$, which proves Theorem~\ref{theorem:2}. This argument also applies at $M=0$ and
$M=N$.

%% file: sections/conclusion.tex
\section{Conclusion}\label{sec:conclusion}

For $N,K\geq3$, the minimum cache size at which demand-private delivery attains the single-user
cut-set bound exceeds the MAN operating point $N(K-1)/K$ by $N/\{K[1+K(N-1)]\}$. Throughout
this gap, conventional caching already serves all users at the single-user rate. Demand privacy
incurs an additional rate that decreases linearly to zero at $M_1$. The optimal private rate
continues along the same line down to $M_2$, although below the MAN point the single-user bound
alone no longer suffices to identify the cost of privacy.

The construction separates the value of the interference from the identities of the requests
that generate it. Perturbations from an adjacent layer let a receiver recover the aggregate
interference together with its cached requested packets, even when several requests coincide.
A random choice of cache coordinates, together with the joint-rank property, conceals the demand-dependent decoding operations in the complete observation. The
converse exploits the same requirement from the receiver's perspective. Other users must be
able to change their requests and decode different files while the receiver's observation law
remains fixed. Combining these constraints across users gives a single supporting line through
two consecutive points of the construction.

How far does the optimality of the achievable tradeoff extend below $M_2$? A first test is to
consider parameters for which $P_2$ and $P_3$ are adjacent vertices of the achievable lower convex
envelope. The present converse varies one user's request at a time while the remaining users
request a common file. Allowing two requests to vary simultaneously could impose additional
decoding constraints on the same caches. The challenge is to retain enough common observations
to combine these constraints into a supporting inequality for the next segment.

A second question is whether the converse can guide the design of the code itself. In our
construction the packet multiplicities in adjacent layers satisfy $a_{s-1}=(N-1)a_s$.
Is this ratio forced by optimality within a suitable class of symmetric layered linear schemes?
At a point of equality, each nonnegative slack entering the converse with positive weight must
vanish. For linear schemes with fixed coefficient matrices, the resulting entropy identities
can be studied through dimensions and intersections of subspaces. Determining which of these
identities constrain the relative sizes of adjacent layers could help derive packet allocations
directly from tight converse bounds.

%% file: appendices/appendix_a.tex
\section{Full Row Rank of the Decoding Coefficient Matrix}\label{sec:appendix_a}

Fix $N,K\geq2$, $j\in[K]$, a user $k$, and a demand realization $d$. Each packet is a vector in
$\mathbb{F}_q^L$, where $L=F/(w_j\log_2q)$. In the dimension counts below, one row or column corresponds
to one packet. Each scalar coefficient matrix acts coordinatewise on all $L$ field coordinates.

The column $\widetilde{Z}_k$ contains $m_j$ packets, and $U_{k,d_k}$ contains $u_j=m_j/N$ packets. Every
retained label $A$ omitting $k$ corresponds to the multicast group $S=A\cup\{k\}$, which contributes
$a_{|A|}$ interference rows. Thus the interference block has $w_j-u_j$ rows. For $k\in S$, both the
perturbation packets' input labels $S$ and the undesired requested terms' labels $S\setminus\{k'\}$ with
$k'\ne k$ contain $k$. Hence all rows in the two blocks act on cached packet coordinates, giving
$G_k(d)\in\mathbb{F}_q^{w_j\times m_j}$:
\begin{equation}\label{eq:96}
\begin{bmatrix} U_{k,d_k}\\
  \col\left( Y_{k,S,\ell}: \substack{k\in S\subseteq[K],\,a_{|S|-1}>0\\
  \ell\in[a_{|S|-1}]} \right) \end{bmatrix} =G_k(d)\widetilde{Z}_k.
\end{equation}

We prove that $G_k(d)$ has full row rank. Consider a linear relation among its rows, equivalently the
formal packet identity
\begin{equation}\label{eq:97}
\eta^{\mathsf{T}}U_{k,d_k} \oplus \bigoplus_{\substack{k\in S\subseteq[K]\\a_{|S|-1}>0}} \theta_S^{\mathsf{T}} \col(Y_{k,S,\ell}:\ell\in[a_{|S|-1}]) =0,
\end{equation}
where $\eta\in\mathbb{F}_q^{u_j}$ and $\theta_S\in\mathbb{F}_q^{a_{|S|-1}}$ are columns. Thus
$\eta^{\mathsf{T}}$ is a $1\times u_j$ row acting on the $u_j$ requested cached packets, and each
$\theta_S^{\mathsf{T}}$ is a $1\times a_{|S|-1}$ row acting on its interference block. Each product is a
single packet in $\mathbb{F}_q^L$. The relation must hold for every library realization with fixed
coefficients.

The elimination proceeds from larger labels to smaller ones: a requested term uses a label one
size below its multicast group, whereas a perturbation uses the group label itself.
Suppose that $\theta_S\ne0$ for at least one $S$. Choose a set $S^\star$ of largest cardinality among
those satisfying $k\in S$, $a_{|S|-1}>0$, and $\theta_S\ne0$. Set all library packets to zero except the
packets
\[
w_{n,S^\star}^{(l)},\qquad n\in[N]\setminus\{d_k\},\quad l\in[a_{|S^\star|}],
\]
which are allowed to vary independently. Then $U_{k,d_k}=0$. By the maximality of $|S^\star|$, any
requested term from an active interference group vanishes: its label could equal $S^\star$ only if the
group's cardinality were $|S^\star|+1$. Perturbations from labels other than $S^\star$ also vanish.
Consequently,~\eqref{eq:97} reduces to
\begin{equation}\label{eq:98}
\theta_{S^\star}^{\mathsf{T}} H_{|S^\star|-1}^{(d\setminus d_k)} \col\left( w_{n,S^\star}^{(l)}: n\in[N]\setminus\{d_k\},\ l\in[a_{|S^\star|}] \right)=0,
\end{equation}
where $H_{|S^\star|-1}^{(d\setminus d_k)}$ is obtained from $H_{|S^\star|-1}$ by deleting the column
block corresponding to file $W_{d_k}$. Since the retained packets vary independently, their coefficient
row must be zero:
\begin{equation}\label{eq:99}
\theta_{S^\star}^{\mathsf{T}} H_{|S^\star|-1}^{(d\setminus d_k)}=0.
\end{equation}

For an eligible set $S$ of size $s$, $H_{s-1}$ has $a_{s-1}$ rows and $Na_s$ columns. The choice $q\ge
N(N-1)^{j-1}$ in~\eqref{eq:26} permits $Na_s$ distinct evaluation points, since $s\ge K-j+1$. After the
deletion, $a_{s-1}=(N-1)a_s$ columns remain. The product in~\eqref{eq:98} therefore has dimensions
$(1\times a_{s-1})(a_{s-1}\times a_{s-1})$ acting on $a_{s-1}$ packets, with $s=|S^\star|$. The retained
columns form an invertible square Vandermonde matrix, so~\eqref{eq:99} implies $\theta_{S^\star}=0$, a
contradiction. Thus $\theta_S=0$ for every eligible $S$.

Returning to~\eqref{eq:97} with arbitrary library values gives $\eta^{\mathsf{T}}U_{k,d_k}=0$. The
packets in $U_{k,d_k}$ are distinct library packets and can vary independently; hence $\eta=0$.
Therefore, $G_k(d)$ has full row rank $w_j$.

To complete the basis, consider the non-requested cached packet coordinates. For each eligible $S$
containing $k$, its label contributes exactly $(N-1)a_{|S|}=a_{|S|-1}$ such coordinates. Their total is
$w_j-u_j$, the number of interference rows. The other non-requested cached coordinates have label size
$K-j$; their number is $(m_j-u_j)-(w_j-u_j)=m_j-w_j$. Let $E_k(d)\in\mathbb{F}_q^{(m_j-w_j)\times m_j}$
select these coordinates in the prescribed order. Stacking the two matrices gives
\begin{equation}\label{eq:100}
\Gamma_k(d)= \begin{bmatrix} G_k(d)\\
  E_k(d) \end{bmatrix} \in\GL(m_j,q).
\end{equation}

The requested-file component is
\begin{equation}\label{eq:101}
U_{k,d_k} =\col\left( w_{d_k,S}^{(l)}: k\in S\subseteq[K],\ l\in[a_{|S|}] \right).
\end{equation}

The remaining basis-completion component can be chosen as
\begin{equation}\label{eq:102}
V_k=E_k(d)\widetilde{Z}_k =\col\left( w_{n,S}^{(l)}: \begin{array}{l} n\in[N]\setminus\{d_k\},\ k\in S\subseteq[K],\\
  |S|=K-j,\ l\in[a_{K-j}] \end{array} \right).
\end{equation}

To verify the claimed invertibility, consider a relation involving the rows of $G_k(d)$ and $E_k(d)$. The
largest-active-label argument above still applies because the columns selected by $E_k(d)$ have label
size $K-j$, below every eligible multicast label. It eliminates all interference coefficients. The
remaining rows, from $U_{k,d_k}$ and $V_k$, select disjoint library coordinates, so their coefficients
also vanish. The resulting $m_j\times m_j$ matrix $\Gamma_k(d)$ depends on $d$ and the fixed public
construction parameters. With $T_k\in\GL(m_j,q)$, the product $J_k^d=\Gamma_k(d)T_k^{-1}$ is invertible
and $J_k^dZ_k=\Gamma_k(d)\widetilde{Z}_k$.

If $j=1$, only $S=[K]$ is eligible. The perturbation matrix is $(N-1)\times N$, and the block lengths are
$1+(K-1)(N-1)$, $N-1$, and $(K-1)(N-1)^2$, respectively. In Example~\ref{example:1} these are $5$, $2$, and $8$, so
$G_k(d)$ is $7\times15$ and $\Gamma_k(d)$ is $15\times15$. If $j=K$, the smallest retained label is empty
and contributes no cache coordinates. In this case $m_j=w_j=N^K$, $V_k$ is empty, and $G_k(d)$ itself is
square and invertible. Singleton multicast groups are eligible and use $a_0=(N-1)a_1$ interference rows.

%% file: appendices/appendix_b.tex
\section{Linear Independence of Cached and Multicast Packets}\label{sec:appendix_b}

Fix $N,K\geq2$, $j\in[K]$, a user $k$, and a demand realization $d$. Order the $Nw_j$ library packets
with the $m_j$ packets of $\widetilde{Z}_k$ first, followed by a column $S_k$ of all uncached packets.
Within $\widetilde{Z}_k$ use the placement order. Let $\mathbf{X}^d$ collect the $r_j$ multicast packets
in their public order. At the packet level, the joint map is
\begin{equation}\label{eq:103}
\begin{bmatrix} Z_k\\
  \mathbf{X}^d\end{bmatrix} = \begin{bmatrix} T_k & 0\\
  C_k(d) & A_k(d) \end{bmatrix} \begin{bmatrix}\widetilde{Z}_k\\
  S_k\end{bmatrix}.
\end{equation}

Here $C_k(d)$ is $r_j\times m_j$ and $A_k(d)$ is $r_j\times(Nw_j-m_j)$. Their rows are the restrictions
of the multicast coefficient rows to cached and uncached columns, respectively. In group $S$, the
perturbation coefficients are $H_{|S|-1}$ on the library columns with label $S$, and each requested term
contributes a unit coefficient at its packet column as in~\eqref{eq:34}. All other coefficients are zero.
Each matrix acts on all $L=F/(w_j\log_2q)$ field coordinates of a packet. Since $T_k$ is invertible,
multiplication of the first block row by $T_k^{-1}$ and elimination of $C_k(d)$ show that the joint rank
is $m_j+\operatorname{rank}A_k(d)$.

Order the two groups of rows of $A_k(d)$ by whether $k\notin S$ or $k\in S$. Among the uncached columns,
let $\mathcal R_k$ be the missing requested-file coordinates and let $\mathcal U_k$ be the other uncached
coordinates. In the row block for $k\in S$, only the desired term remains after restricting to uncached
columns. The bijection $S\mapsto S\setminus\{k\}$ orders these rows and $\mathcal R_k$ so their
restriction to $\mathcal R_k$ is the identity of size $w_j-u_j$. Their restriction to $\mathcal U_k$ is
zero. With columns ordered as $(\mathcal U_k,\mathcal R_k)$, the resulting block form is
\[
A_k(d)= \begin{bmatrix} A_{0,\mathcal U}&A_{0,\mathcal R}\\
  0&I_{w_j-u_j} \end{bmatrix}.
\]

The first block row has $r_j-(w_j-u_j)$ rows. We now prove full row rank by examining a relation among
the original cache and multicast coefficient rows.

Consider a linear relation among these rows. Equivalently, for every realization of the file library,
\begin{equation}\label{eq:104}
\mu^{\mathsf{T}}\widetilde{Z}_k \oplus \bigoplus_{\substack{\emptyset\ne S\subseteq[K]\\a_{|S|-1}>0}} \lambda_S^{\mathsf{T}} \col(X_{S,\ell}:\ell\in[a_{|S|-1}]) =0,
\end{equation}
where $\mu\in\mathbb{F}_q^{m_j}$ and $\lambda_S\in\mathbb{F}_q^{a_{|S|-1}}$ are columns. Their transposes
act on the corresponding packet columns, and the zero on the right denotes the zero packet in
$\mathbb{F}_q^L$.

First eliminate the groups omitting $k$ using non-requested uncached coordinates. The remaining
groups containing $k$ then have distinct missing requested coordinates as pivots.
First consider multicast groups $S$ for which $k\notin S$. Suppose that $\lambda_S\ne0$ for at least one
such group, and choose one, denoted $S^\star$, of largest cardinality. Let the packets
\[
w_{n,S^\star}^{(l)},\qquad n\in[N]\setminus\{d_k\},\ l\in[a_{|S^\star|}],
\]
vary independently and set all other library packets to zero. Since $k\notin S^\star$, the selected
packets do not occur in $\widetilde{Z}_k$ and belong to $\mathcal U_k$. A requested term from a group $R$
can have label $S^\star$ only if $R=S^\star\cup\{h\}$ for the requesting user $h$. If $h\ne k$, then
$k\notin R$ and $|R|>|S^\star|$, so its coefficient is zero by maximality. If $h=k$, the term is from
file $d_k$, which was excluded from the selected columns. Perturbations with labels other than $S^\star$
vanish as well. Hence~\eqref{eq:104} reduces to
\begin{equation}\label{eq:105}
\lambda_{S^\star}^{\mathsf{T}} \col(N_{S^\star,\ell}: \ell\in[a_{|S^\star|-1}])=0.
\end{equation}

Using the MDS perturbation construction, this is
\begin{equation}\label{eq:106}
\lambda_{S^\star}^{\mathsf{T}} H_{|S^\star|-1}^{(d\setminus d_k)} \col\left( w_{n,S^\star}^{(l)}: n\in[N]\setminus\{d_k\},\ l\in[a_{|S^\star|}] \right)=0.
\end{equation}

The selected packets vary independently, so
\begin{equation}\label{eq:107}
\lambda_{S^\star}^{\mathsf{T}} H_{|S^\star|-1}^{(d\setminus d_k)}=0.
\end{equation}

Here $H_{|S^\star|-1}^{(d\setminus d_k)}$ is obtained by deleting the $a_{|S^\star|}$ columns of file
$d_k$ from $H_{|S^\star|-1}$. Its dimensions are $a_{|S^\star|-1}\times a_{|S^\star|-1}$, since
$(N-1)a_{|S^\star|}=a_{|S^\star|-1}$. Its distinct evaluation points, ensured by~\eqref{eq:26}, make it
invertible. This forces $\lambda_{S^\star}=0$, a contradiction. Thus $\lambda_S=0$ for every group with
$k\notin S$.

Next consider groups $S$ with $k\in S$. Suppose that $\lambda_S\ne0$ for one such group
$S=S^{\star\star}$. Let the requested packets
\[
w_{d_k,S^{\star\star}\setminus\{k\}}^{(\ell)}, \qquad \ell\in[a_{|S^{\star\star}|-1}],
\]
vary independently and set all other library packets to zero. Since $k\notin
S^{\star\star}\setminus\{k\}$, these packets do not occur in $\widetilde{Z}_k$. They also do not occur in
any interference packet $Y_{k,S,\ell}$, whose packet labels contain $k$. Therefore, only the
corresponding requested-packet terms in the multicast group $X_{S^{\star\star},\ell}$ remain
in~\eqref{eq:104}, which becomes
\begin{equation}\label{eq:108}
\lambda_{S^{\star\star}}^{\mathsf{T}} \col\left( w_{d_k,S^{\star\star}\setminus\{k\}}^{(\ell)}: \ell\in[a_{|S^{\star\star}|-1}] \right)=0.
\end{equation}

Independence of the selected packets implies $\lambda_{S^{\star\star}}=0$, a contradiction. Hence
$\lambda_S=0$ for every group with $k\in S$.

Finally, returning to~\eqref{eq:104} with arbitrary library values gives
$\mu^{\mathsf{T}}\widetilde{Z}_k=0$. Since the entries of $\widetilde{Z}_k$ are distinct library packets,
they vary independently, and therefore $\mu=0$. Thus the joint matrix in~\eqref{eq:103} has rank
$m_j+r_j$ and $A_k(d)$ has rank $r_j$. This is a statement about row independence in the library
coefficient space; equivalently the map onto the $m_j+r_j$ output packet coordinates is surjective.
Conditional on $D=d$ and all public decoding matrices, $T_k$ is fixed and invertible and the library
remains uniform, as established in the privacy proof. Consequently the joint output is uniform on
$\mathbb{F}_q^{(m_j+r_j)L}$.

For $j=1$ there are no multicast groups omitting $k$, so only the identity block on the missing requested
coordinates is needed. In Example~\ref{example:1}, the joint matrix has dimensions $17\times21$: the $15$ cache rows
are independent and the two multicast rows reduce to the two missing requested coordinates modulo the
cache rows. For $j=K$, the missing coordinates include packets with empty label; their singleton
multicast group obeys the same identity-block argument. Groups omitting $k$ still satisfy the Vandermonde
argument because every eligible group is nonempty.

%% file: sections/acknowledgment.tex
\section*{Acknowledgment}\label{sec:acknowledgment}

\noindent\textbf{Generative-AI Use Disclosure:} The authors used OpenAI Codex to explore proof
strategies, develop intermediate derivations, check algebraic and probabilistic calculations, and
identify potential gaps in the arguments in Sections III--V and Appendices A and B. Codex also assisted
with drafting and editing the exposition, including the Introduction, System Model, and Conclusion. The
authors take full responsibility for the manuscript, including its mathematical statements, proofs, and
references.